\documentclass[aps, prd, showkeys, twocolumn, superscriptaddress, nofootinbib, floatfix]{revtex4-2}

\usepackage{amsmath,amssymb}
\usepackage{graphicx}
\usepackage{dcolumn}
\usepackage{bm}
\usepackage[normalem]{ulem}

\usepackage[bookmarksnumbered, pdfpagelabels=true, plainpages=false, colorlinks=true, linkcolor=blue, citecolor=blue, urlcolor=blue]{hyperref}

\usepackage{url}
\usepackage{xcolor}
\usepackage[T1]{fontenc}
\usepackage{amssymb}
\usepackage{subcaption}

\begin{document}

\title{Axial perturbations of viscous stars: quasinormal modes, tidal response, and gravitational-wave scattering}

\author{Amanda Guerrieri}
\email{amguerrieri@cbpf.br}
\affiliation{CBPF -- Centro Brasileiro de Pesquisas F\'{\i}sicas, 22290-180, Rio de Janeiro, RJ, Brazil.}

\author{Gabriel S. Rocha}
\email{gabrielsr@id.uff.br}
\affiliation{Instituto de F\'{\i}sica, Universidade Federal Fluminense, Niter\'{o}i, Rio de Janeiro, 24210-346, Brazil}

\author{Gabriel S. Denicol}
\email{gsdenicol@id.uff.br}
\affiliation{Instituto de F\'{\i}sica, Universidade Federal Fluminense, Niter\'{o}i, Rio de Janeiro, 24210-346, Brazil}

\author{Raissa F. P. Mendes}
\email{rfpmendes@id.uff.br}
\affiliation{Instituto de F\'{\i}sica, Universidade Federal Fluminense, Niter\'{o}i, Rio de Janeiro, 24210-346, Brazil}
\affiliation{CBPF -- Centro Brasileiro de Pesquisas F\'{\i}sicas, 22290-180, Rio de Janeiro, RJ, Brazil.}

\begin{abstract}
Neutron-star dynamics offer a potential window into the transport properties of matter at supranuclear densities. In this work, we investigate axial (odd-parity) perturbations of relativistic viscous stars, comparing three frameworks of relativistic dissipative hydrodynamics: Navier–Stokes, Israel–Stewart, and BDNK theories. We provide a comprehensive characterization of the axial quasinormal-mode spectrum, shedding light on the nature of previously identified viscosity-driven modes.
We also investigate the gravitomagnetic tidal response of viscous stars, uncovering a viscosity-induced transition between the static and irrotational perfect-fluid limits as the tidal frequency increases. The transition is shown to be governed by the excitation of the fundamental viscous mode, which is purely diffusive in the small-viscosity regime. Finally, we investigate the scattering of gravitational waves by a viscous star and show that its high-frequency reflectivity can differ significantly between causal Israel–Stewart and BDNK theories. This highlights gravitational-wave scattering as a potentially valuable probe of the microscopic dissipative dynamics.
\end{abstract}

\maketitle

\section{Introduction}

Dissipative processes in neutron stars have recently attracted increasing attention, particularly in light of the prospect of detecting their imprints in gravitational-wave observations of neutron-star mergers \cite{Alford:2017rxf,Most:2022yhe,Ripley:2023qxo,Ripley:2023lsq,Chabanov:2023blf}. Viscosity can influence both the dynamical evolution and the oscillation spectrum of neutron stars, potentially affecting the gravitational-wave signals emitted during these events.
A detailed understanding of dissipative effects is therefore essential for assessing whether, and to what extent, gravitational-wave observations can probe the microphysics of dense nuclear matter beyond the equilibrium equation of state. An important question in this context is whether the observable effects of dissipation are determined solely by the leading-order transport properties of the fluid or whether they are also sensitive to the particular description of its transient dissipative dynamics \cite{Denicol:2026qqk,Keeble:2026zms}.

In this work, we investigate axial perturbations of relativistic viscous stars within three formulations of relativistic dissipative hydrodynamics: Navier-Stokes \cite{landau:59fluid,Eckart:1940te}, Israel-Stewart \cite{Israel:1979wp}, and BDNK \cite{Bemfica:2017wps,Bemfica:2020zjp,Kovtun:2019hdm} theories. Our aim is to assess the effects of viscosity on (i) their axial quasinormal mode spectrum, (ii) their response to an external gravitomagnetic tidal field, and (iii) their scattering of incident gravitational waves. By systematically comparing the predictions of these theories, we seek to distinguish effects that are robust consequences of the leading-order dissipative properties of the fluid from those that depend on the particular hydrodynamic formulation employed.\\

\noindent \textit{Axial quasinormal modes.} The axial oscillation spectrum of nonrotating perfect-fluid stars consists exclusively of spacetime, or $w$-modes \cite{Chandrasekhar:1991fi,Kokkotas1992,Kokkotas1994, Nollert:1999ji,Kokkotas:1999bd,Thorne1967}. Recent studies within BDNK theory \cite{Boyanov:2024jge,Bussieres:2026rnz} (see also \cite{Katagiri:2026jgp}) have investigated the effects of viscosity on the $w$-mode spectrum and identified a new family of modes driven by shear viscosity. Here, we elucidate the nature of these viscous modes, which arise from the shear dynamics of the fluid. We show that their spectrum is accurately approximated by neglecting metric perturbations (a Cowling-type approximation \cite{Cowling:1941nqk}) and that, for suitable choices of the transport coefficients, the resulting perturbation equations can be cast into Sturm-Liouville form, enabling us to derive analytical expressions for the complex mode frequencies in terms of the corresponding real eigenvalues. We show that, while Navier-Stokes theory predicts a single branch of purely diffusive modes, Israel-Stewart and BDNK theories feature both a hydrodynamic diffusion branch and a nonhydrodynamic relaxation branch, which merge into pairs of propagating, damped modes at sufficiently large shear viscosities.

We use this transition to characterize the breakdown of hydrodynamic universality, i.e., the equivalence between different hydrodynamic formulations in the long-wavelength regime \cite{Denicol:2026qqk}. We show that causality and hydrodynamic universality impose competing restrictions on the additional timescales introduced in Israel-Stewart and BDNK theories, and explore the sensitivity of the viscous spectrum to the choice of matching conditions in BDNK theory. In contrast to radial oscillations of bulk-viscous stars \cite{Mendes:2025oib,Denicol:2026qqk,Keeble:2026zms}, the breakdown of hydrodynamic universality enforced by causality occurs here at shear viscosities considerably larger than current estimates for neutron-star matter \cite{1976ApJ...206..218F,1979ApJ...230..847F,Shternin:2008es}. \\

\noindent \textit{Gravitomagnetic tidal response.} 
Next, we apply our formalism to investigate the tidal response of relativistic viscous stars to an external gravitomagnetic tidal field. This response encodes information about the star's internal structure through its gravitomagnetic tidal Love numbers. These quantities have been extensively studied for perfect-fluid stars, both in nonrotating \cite{Binnington:2009bb,Damour:2009vw,Landry:2015cva,Pani:2018inf} and rotating \cite{Flanagan:2006sb,Pani:2015hfa,Landry:2017piv,Poisson:2020mdi, Poisson:2020eki} backgrounds. Viscous effects have been incorporated into studies of gravitoelectric (polar) tidal perturbations \cite{HegadeKR:2024agt,Ghosh:2026ldg,Savic:2026cgy}, but, to the best of our knowledge, their impact on gravitomagnetic (axial) tides remains unexplored.

Here, we compute the frequency-dependent, complex gravitomagnetic tidal response function of a viscous star, working to leading order in both the tidal frequency and the shear viscosity. We find that the response undergoes a transition between the static and irrotational perfect-fluid limits \cite{Landry:2015cva,Pani:2018inf}, controlled by the characteristic damping rate of the fundamental viscous mode, $\Lambda_0$. At low frequencies, $\omega\ll\Lambda_0$, viscosity efficiently damps the differential fluid motion, and the static limit is recovered. In the opposite regime, $\omega\gg\Lambda_0$, the tidal field varies too rapidly for viscous diffusion to redistribute momentum, and the irrotational limit is recovered. Between these two regimes, the response acquires a significant imaginary component, whose magnitude peaks around $\omega\approx\Lambda_0$. For shear viscosities compatible with current  microscopic estimates, however, we find that this transition occurs at frequencies far below the frequency band of current gravitational-wave observatories. \\

\noindent \textit{Gravitational-wave scattering.} As a final application, we investigate the scattering of gravitational waves by a viscous star. The axial reflection coefficient of a relativistic viscous star was recently computed within BDNK theory \cite{Boyanov:2024jge} (see also \cite{Redondo-Yuste:2025ktt}). The authors showed that it recovers Press's law \cite{Press:1979rd} in the high-frequency limit and that sufficiently compact, highly viscous configurations can reproduce the absorption properties of a black hole with the same mass.

Here, we compute the axial reflection coefficient within Navier–Stokes, Israel–Stewart, and BDNK theories, and find that it discriminates sharply between causal Israel–Stewart and BDNK models. The Navier–Stokes and BDNK predictions are very similar: the reflectivity decreases monotonically with frequency, approaching a constant value. Israel–Stewart theory, by contrast, predicts a nonmonotonic behavior: the reflectivity first decreases, reaches a minimum, and then increases towards unity. Thus, at sufficiently high frequencies, the star becomes increasingly transparent to incident gravitational waves.

This qualitative difference originates from the distinct ways in which the gravitational wave couples to the matter degrees of freedom in the different theories. In particular, the high-frequency behavior predicted by Press's dispersion relation, and the associated absorption, do not carry over to the case with shear relaxation. The high-frequency reflectivity may therefore provide a genuinely nonhydrodynamic observable, capable of probing features of the dissipative dynamics that are not captured by the leading-order hydrodynamic description. 
\\

The remainder of the paper is organized as follows. We begin in Sec.~\ref{sec:framework} by introducing the general framework and the dissipative hydrodynamic theories considered in this work: relativistic Navier–Stokes, Israel–Stewart, and BDNK theories. After briefly reviewing the main features of each formulation, we show that, in the linear axial sector, all three can be cast within the Israel–Stewart framework, given suitable choices of the transport coefficients. This unified formulation proves convenient for comparing the predictions of the different theories.
In Sec.~\ref{sec:axial-pert}, we present the basic perturbation equations governing axial oscillations of viscous stars, their response to an external gravitomagnetic tidal field, and the scattering of incident gravitational waves. 
Our results are presented in Secs.~\ref{sec:results} and \ref{sec:breakdown} and our conclusions are stated in Sec.~\ref{sec:conclusions}. Unless stated otherwise, we adopt geometric units $G=c=1$ and the metric signature $(-,+,+,+)$.

%===========================================================
\section{Framework} \label{sec:framework}

The dynamics of a relativistic fluid coupled to gravity is governed by the Einstein equations,
\begin{equation}
\label{eq:EFE}
G_{\mu\nu} \equiv R_{\mu\nu}
-\frac{1}{2}g_{\mu\nu}R
=8\pi T_{\mu\nu},
\end{equation}
together with the local conservation laws for energy-momentum and baryon number,
\begin{subequations}
\label{eq:CL}
\begin{align}
\label{eq:CL-emt}
\nabla_\mu T^{\mu\nu} &= 0,\\
\label{eq:CL-d4c}
\nabla_\mu N^\mu &= 0,
\end{align}
\end{subequations}
where $T^{\mu\nu}$ is the energy-momentum tensor and $N^\mu$ is the conserved baryon current. To close this system, the energy-momentum tensor and baryon current must be specified in terms of the hydrodynamic variables, together with an equation of state and appropriate constitutive relations describing  dissipative effects.

The energy-momentum tensor and baryon current can be expressed in terms of hydrodynamic fields. For this purpose, one introduces a future-directed timelike vector $u^\mu$, normalized according to $u_\mu u^\mu=-1$, and the transverse projector $\Delta^{\mu\nu}=g^{\mu\nu}+u^\mu u^\nu$. The conserved currents admit the following tensor decomposition \cite{Denicol:2021},
\begin{align}
 T^{\mu\nu}&=\mathcal{E} u^\mu u^\nu+\mathcal{P}\Delta^{\mu\nu}
 +2u^{(\mu}Q^{\nu)}+\pi^{\mu\nu},\\
 N^\mu&=\mathcal{N} u^\mu+\mathcal{J}^\mu.
\end{align}
Here $\mathcal{E}=u_\mu u_\nu T^{\mu\nu}$, $\mathcal{N}=-u_\mu N^\mu$, and $\mathcal{P}=\Delta_{\mu\nu}T^{\mu\nu}/3$ are, respectively, the total energy density, the total baryon density, and the total isotropic pressure measured in the local rest frame specified by $u^\mu$. The energy and baryon diffusion currents satisfy $u_\mu Q^\mu=u_\mu \mathcal{J}^\mu=0$, while the shear stress tensor satisfies $u_\mu\pi^{\mu\nu}=0$ and $\pi^\mu{}_{\mu}=0$.

For the sake of convenience, we write down the conservation laws projected onto the directions parallel and orthogonal to $u^\mu$,
\begin{subequations}
\label{eq:projected_conservation}
\begin{align}
D\mathcal{N}+\mathcal{N}\theta
&=-\nabla_\mu\mathcal{J}^\mu,
\\
D\mathcal{E}+(\mathcal{E}+\mathcal{P})\theta
&=-\nabla_\mu Q^\mu-Q^\mu Du_\mu
\nonumber\\
&\quad-\pi^{\mu\nu}\sigma_{\mu\nu},
\\
(\mathcal{E}+\mathcal{P})Du^\lambda
+\nabla_\perp^\lambda\mathcal{P}
&=-\Delta^\lambda_{\ \nu}DQ^\nu
-Q^\lambda\theta
\nonumber\\
&\quad-Q^\mu\nabla_\mu u^\lambda
-\Delta^\lambda_{\ \nu}
\nabla_\mu\pi^{\mu\nu}, \label{eq:hydro-EoM-umu}
\end{align}
\end{subequations}
where we defined the co-moving derivative $D\equiv u^\mu\nabla_\mu$,
the expansion $\theta\equiv\nabla_\mu u^\mu$, %the acceleration
%$a^\mu\equiv Du^\mu$, 
and the spatial gradient
$\nabla_\perp^\mu\equiv\Delta^{\mu\nu}\nabla_\nu$. The shear tensor is
\begin{equation}\label{eq:shear_tensor}
\sigma^{\mu\nu}=\Delta^{\mu\nu}_{\alpha\beta}\nabla^\alpha u^\beta,
\end{equation}
where we also introduce the double symmetric and traceless projection operator, $\Delta^{\mu\nu}_{\alpha\beta}
=\frac12\left(\Delta^\mu{}_{\alpha}\Delta^\nu{}_{\beta}
+\Delta^\mu{}_{\beta}\Delta^\nu{}_{\alpha}\right)
 -\frac13\Delta^{\mu\nu}\Delta_{\alpha\beta}$, which defines $A^{\langle \mu \nu\rangle} \equiv \Delta^{\mu\nu}_{\alpha \beta} A^{\alpha\beta}$.

\subsection{Hydrodynamic frames and matching conditions}
The equilibrium equation of state can be represented by the functions
$\mathrm{e}(T,\mu)$, $\mathrm{n}(T,\mu)$, and $\mathrm{p}(T,\mu)$, where $T$ and $\mu$ are the local
temperature and chemical potential. Out of equilibrium, the projections $\mathcal{E} = u_{\mu} u_{\nu} T^{\mu \nu}$ and $\mathcal{N} = - u_{\mu} N^{\mu}$ of
the conserved currents need not coincide with the corresponding equilibrium functions.
We therefore write
\begin{equation}
\begin{aligned}
 \mathcal{E}&=\mathrm{e}(T,\mu)+\mathcal{A}_{\mathrm{e}},\\
 \mathcal{N}&=\mathrm{n}(T,\mu)+\mathcal{A}_{\mathrm{n}},\\
 \mathcal{P}&=\mathrm{p}(T,\mu)+\Pi,
\end{aligned}
\end{equation}
where the scalar function $\Pi$ is the bulk viscous pressure; $\mathcal{A}_{\mathrm{e}}$ and $\mathcal{A}_{\mathrm{n}}$ describe nonequilibrium corrections to the energy and baryon densities relative to the selected thermodynamic variables. The equation of state itself is not altered by this decomposition. Rather, the identification of $T$ and $\mu$ with a given nonequilibrium state depends on how the hydrodynamic fields are defined.

This freedom is commonly discussed in terms of hydrodynamic frames and matching conditions \cite{Denicol:2021,degroot1980,Kovtun:2019hdm,Hoult:2020eho}. In a narrow usage, the hydrodynamic frame specifies the definition of $u^\mu$, whereas matching conditions specify the definitions of $T$ and $\mu$ once $u^\mu$ has been chosen. The terminology is not universal: ``frame choice'' or ``matching prescription'' may also refer to the full identification of $(u^\mu,T,\mu)$ with the conserved currents. Here we explicitly distinguish the velocity prescription from thermodynamic matching whenever this distinction is useful.

Two standard velocity prescriptions are the Landau condition \cite{landau:59fluid},
\begin{equation}
 T^{\mu\nu}u_\nu=-\mathcal{E} u^\mu \qquad (Q^\mu=0),
\end{equation}
and the Eckart condition \cite{Eckart:1940te},
\begin{equation}
 N^\mu=\mathcal{N} u^\mu \qquad (\mathcal{J}^\mu=0).
\end{equation}
The former defines the fluid velocity as being aligned with energy flow, while the latter defines it as being aligned with the conserved baryon current. These choices determine the local rest frame used to define the projections $\mathcal{E}$, $\mathcal{N}$, $\mathcal{P}$, $Q^\mu$, and $\mathcal{J}^\mu$.

A conventional thermodynamic matching prescription imposes \cite{landau:59fluid}
\begin{equation}
 \mathcal{A}_{\mathrm{e}}=\mathcal{A}_{\mathrm{n}}=0,
 \qquad \mathcal{E}=\mathrm{e}(T,\mu),\quad \mathcal{N}=\mathrm{n}(T,\mu).
\end{equation}
This fixes $T$ and $\mu$, which can be determined by inverting the thermodynamic relations. More general matching prescriptions allow $\mathcal{A}_{\mathrm{e}}$ and $\mathcal{A}_{\mathrm{n}}$ to be finite. Thus, specifying, e.g., the Eckart velocity does not by itself fix the temperature and chemical potential. In this work we adopt the Eckart velocity throughout, but distinguish conventional thermodynamic matching, used below for Navier-Stokes and Israel-Stewart, from the generalized matching allowed in BDNK.

\subsection{Navier-Stokes and Israel-Stewart theories in the Eckart frame} \label{sec:NSandIS}

We first consider the conventional Eckart prescription \cite{Eckart:1940te}
\begin{equation}
 \mathcal{J}^\mu=0,\qquad \mathcal{A}_{\mathrm{e}}=\mathcal{A}_{\mathrm{n}}=0.
\end{equation}
In relativistic Navier-Stokes theory the dissipative currents are given
algebraically by first-order spacelike gradients. For a fluid with a conserved baryon
current, the constitutive relations are \cite{Eckart:1940te}
\begin{equation}
\begin{aligned}
\label{eq:NS}
 \Pi&=-\zeta\theta,\\
 Q^\mu&=\lambda_Q\nabla_\perp^\mu\alpha,\\
 \pi^{\mu\nu}&=-2\eta\sigma^{\mu\nu},
\end{aligned}
\end{equation}
where we introduced the thermal potential, $\alpha \equiv \mu/T$. Here $\zeta$ and $\eta$ are the bulk and shear viscosities, respectively, while $\lambda_Q$ is the heat-diffusion coefficient. However, the resulting relativistic Navier-Stokes  equations are generically acausal and unstable \cite{pichon:65etude,hiscock:85generic}, preventing their use as a general description of relativistic fluid dynamics.

Israel-Stewart theory instead promotes $\Pi$, $Q^\mu$, and
$\pi^{\mu\nu}$ to independent dissipative variables. Keeping the terms
relevant for a linear analysis and the dissipative couplings retained in the
present model, we write \cite{Israel:1979wp}
\begin{subequations}
\label{eq:IS_full}
\begin{align}
 \tau_\Pi D\Pi+\Pi
 &=-\zeta\theta-\ell_{\Pi Q}\nabla_\mu Q^\mu+\cdots,\\
 \tau_Q\Delta^\mu{}_{\nu}DQ^\nu+Q^\mu
 &=\lambda_Q\nabla_\perp^\mu\alpha
 -\ell_{Q\Pi}\nabla_\perp^\mu\Pi
 \nonumber \\
 &+\ell_{Q\pi}\Delta^\mu{}_{\nu}\nabla_\lambda\pi^{\lambda\nu}
 +\cdots, \\
 \tau_\pi\Delta^{\mu\nu}_{\alpha\beta}D\pi^{\alpha\beta}
 +\pi^{\mu\nu}
 &=-2\eta\sigma^{\mu\nu}
 +\ell_{\pi Q}\nabla_\perp^{\langle\mu}Q^{\nu\rangle}
 +\cdots.
\end{align}
\end{subequations}
The ellipses stand for additional higher-order terms \cite{Denicol:2012cn,BRSSS},
including nonlinear couplings, which are not required for the problem considered here. The coefficients $\tau_\Pi$, $\tau_Q$, and $\tau_\pi$ are relaxation times for bulk pressure, heat flux, and shear stress, respectively. The coefficients $\ell_{\Pi Q}$, $\ell_{Q\Pi}$, $\ell_{Q\pi}$, and $\ell_{\pi Q}$ describe couplings among dissipative currents. We refer to the case without these cross-couplings (i.e., $\ell_{\Pi Q} = \ell_{Q\Pi} = \ell_{Q\pi} = \ell_{\pi Q} =0$) as the \textit{minimal Israel-Stewart model}. The Navier-Stokes relations are recovered formally when relaxation times and the coupling coefficients vanish.

\subsection{BDNK theory and generalized thermodynamic matching}

The BDNK framework \cite{Bemfica:2017wps,Bemfica:2020zjp,Kovtun:2019hdm} provides an alternative approach to constructing causal and stable relativistic hydrodynamics without promoting the dissipative currents to independent dynamical variables. In conventional Navier-Stokes theory, the constitutive relations are expressed solely in terms of spacelike gradients, since the leading-order conservation laws allow comoving derivatives of the hydrodynamic fields to be expressed in terms of their spacelike gradients. BDNK abandons this reduction, effectively retaining contributions of higher order in the (spacelike) gradient expansion.

Different matching conditions are related by redefinitions of the hydrodynamic fields \cite{Kovtun:2019hdm,Hoult:2020eho}. At first order, these transformations can involve both comoving and spacelike derivatives, thereby modifying the corresponding transport coefficients without changing the physical content of the theory to first order in gradients. Thus, specifying the additional BDNK coefficients effectively amounts to choosing a matching prescription. This freedom is central to the BDNK construction, since appropriate choices of the additional coefficients can render the equations causal and strongly hyperbolic.

For simplicity, in the present work we adopt the Eckart definition of the fluid velocity, $\mathcal{J}^\mu=0$, and impose $\mathcal{A}_{\mathrm n}=0$, while allowing a nonvanishing nonequilibrium correction to the energy density. The BDNK constitutive relations then take the form \cite{Bemfica:2020zjp,Bemfica:2019knx}
\begin{subequations}
\begin{align}
\Pi &= -\zeta\theta
+\tau_\Pi^\star
\left[D\mathrm e+(\mathrm e+\mathrm p)\theta\right],
\\
\mathcal A_{\mathrm e} &=
-\chi\theta
+\tau_\mathcal{A}^\star
\left[D\mathrm e+(\mathrm e+\mathrm p)\theta\right],
\\
Q^\mu &= \lambda_Q\nabla_\perp^\mu\alpha
+\tau_Q^\star
\left[
(\mathrm e+\mathrm p)D u^\mu+
\nabla_\perp^\mu\mathrm p
\right], \label{eq:BDNK-Q}
\\
\pi^{\mu\nu} &= -2\eta\sigma^{\mu\nu}.
\end{align}
\end{subequations}
The coefficients $\zeta$, $\chi$, $\lambda_Q$ and $\eta$ characterize the complete first-order contributions and coincide with their Navier-Stokes counterparts\footnote{The transport coefficient $\chi$ did not appear in our previous discussion of Navier-Stokes theory because Eckart matching conditions were imposed.}. In contrast, $\tau_\Pi^\star$, $\tau_\mathcal{A}^\star$, and $\tau_Q^\star$ have dimensions of time and multiply terms that are formally of higher order in the gradient expansion\footnote{This follows from the fact that the combinations $D\mathrm e+(\mathrm e+\mathrm p)\theta$ and $(\mathrm e+\mathrm p)Du^\mu+\nabla_\perp^\mu\mathrm p$ vanish upon imposing the ideal conservation equations.}. Unlike the relaxation times governing the evolution of independent dissipative currents in Israel-Stewart theory, these effective timescales do not necessarily characterize microscopic relaxation processes, but specify the particular matching prescription adopted in the formulation. Most importantly, the corresponding higher-order contributions are retained not to systematically improve the accuracy of the gradient expansion, but to regularize the relativistic Navier-Stokes equations. They modify the principal part of the evolution equations and, for suitable choices of the additional timescales, can render the theory causal and strongly hyperbolic \cite{Bemfica:2020zjp,Disconzi:2023rtt,Patel:2026dba}.

\subsection{Hydrodynamic equations relevant to axial perturbations}
\label{sec:mapping}

In this work, we focus on linear axial perturbations of static, spherically symmetric relativistic stars. Such perturbations leave all scalar quantities unchanged, including the thermodynamic fields. In particular, the dissipative corrections to the energy density and isotropic pressure vanish, $\mathcal{A}_\mathrm{e}=\Pi=0$, and the only dissipative currents relevant to our analysis are the heat flux and the shear-stress tensor. Furthermore, since the thermal potential $\alpha$ is unperturbed and assumed to be constant at the background level, the term $\lambda_Q\nabla_\perp^\mu\alpha$ does not contribute to the axial sector. Thus, the Navier-Stokes contribution to the heat flux vanishes.

For the sake of convenience, we now rewrite the equations of motion for the dissipative currents retaining only the contributions relevant to axial perturbations. Within the Israel-Stewart formulation introduced in Sec.~\ref{sec:NSandIS}, these read
\begin{subequations}
\label{eq:axial_const_relations}
\begin{align}
\label{eq:axial_IS_Q}
\tau_Q \Delta^\mu_\nu DQ^\nu + Q^\mu
&= \ell_{Q\pi}\Delta^\mu_\nu
\nabla_\lambda\pi^{\lambda\nu},
\\
\tau_\pi\Delta^{\mu\nu}_{\alpha\beta}
D\pi^{\alpha\beta}+\pi^{\mu\nu}
&= -2\eta\sigma^{\mu\nu}
+\ell_{\pi Q}\nabla_\perp^{\langle\mu}Q^{\nu\rangle}.
\label{eq:axial_IS_pi}
\end{align}
\end{subequations}
The minimal Israel-Stewart formulation corresponds to $\ell_{Q\pi}=\ell_{\pi Q}=0$, while the Navier-Stokes constitutive relations are recovered by further setting $\tau_Q=\tau_\pi=0$.

In BDNK theory, the corresponding constitutive relations simplify to
\begin{subequations}
\begin{align}
Q^\mu &= \tau_Q^\star
\left[(\mathrm{e}+\mathrm{p})Du^\mu+\nabla_\perp^\mu \mathrm{p}\right],
\\
\pi^{\mu\nu} &= -2\eta\sigma^{\mu\nu}.
\end{align}
\end{subequations}
Although the constitutive relations of BDNK and Israel-Stewart theories have rather different structures, a direct connection between the two formulations can be established \cite{Noronha:2021syv}. Eliminating the comoving derivative of the fluid velocity in the BDNK constitutive relation for the heat flux using the momentum conservation equation, Eq.~\eqref{eq:hydro-EoM-umu}, we obtain
\begin{equation}
\label{eq:IS-from-BDNK}
\begin{aligned}
\tau_Q^\star \Delta^\mu_\nu DQ^\nu + Q^\mu
= -\tau_Q^\star \Delta^\mu_\nu
\nabla_\lambda\pi^{\lambda\nu}.
\end{aligned}
\end{equation}
The constitutive relation for the heat flux thus acquires the form of an Israel-Stewart relaxation equation, with both the relaxation time and the coupling to the shear-stress tensor determined by the single parameter $\tau_Q^\star$. In particular, the BDNK equations in the axial sector are recovered from the Israel-Stewart equations by identifying,
\begin{equation} \label{eq:BDNKtoIS}
\tau_Q=\tau_Q^\star,\qquad
\ell_{Q\pi}=-\tau_Q^\star,\qquad
\tau_\pi=\ell_{\pi Q}=0.
\end{equation}
In this representation, the freedom in the choice of the BDNK matching prescription translates into a freedom in the choice of the heat-flux relaxation time, which, in turn, determines the coupling to the shear-stress tensor.

Thus, for the purposes of studying linear axial perturbations, all three hydrodynamic formulations considered in this work can be cast within the Israel-Stewart framework through appropriate choices of transport coefficients. Table~\ref{tab:theories} summarizes the nontrivial transport coefficients for each of these formulations. 

%===========================================================

\subsection{Equation of state and transport prescriptions}
\label{sec:eos-transp}

We adopt a cold, polytropic equation of state (EoS) of the form\footnote{Strictly speaking, a $T=0$ EoS is inconsistent with the assumption of a constant, finite thermal potential, $\alpha = \mu/T$. One could instead employ a finite-temperature EoS; however, finite-temperature effects are expected to have a negligible impact on our results \cite{Guerrieri:2026jbm}.}
\begin{equation}
\mathrm{p} = K \rho^\gamma,
\end{equation}
where $\gamma = 2$ is the polytropic exponent and $\rho = m_b \mathrm{n}$ is the rest-mass density, with $m_b$ denoting the baryon (neutron) mass. We set $K = 0.06 c^2/\rho_\mathrm{sat}$, where $\rho_\mathrm{sat} = 2.7 \times 10^{14} \,\mathrm{g/cm}^3$. The energy density is obtained as 
\begin{equation}
    \mathrm{e} = \rho + \frac{\mathrm{p}}{\gamma - 1}.
\end{equation}

For axial perturbations, the primary transport coefficient is the shear viscosity, which we parametrize as
\begin{equation} \label{eq:eta_prescription}
\eta = t_\eta e^{\nu/2} c_s^2 (\mathrm{e} + \mathrm{p}),
\end{equation}
where $c_s = \sqrt{d\mathrm{p}/d\mathrm{e}}$ is the speed of sound and $t_\eta$ is a parameter with dimensions of time. Equation \eqref{eq:eta_prescription} also contains a redshift factor $e^{\nu/2}$, an order-of-one quantity introduced for later convenience. 

In Navier–Stokes theory, shear viscosity is the only relevant transport coefficient for axial perturbations. In the minimal Israel–Stewart model, we will show that the heat flux decouples from the axial sector and is dynamically trivial. Consequently, the axial spectrum in that model is independent of the heat-flux relaxation time, $\tau_Q$. The only additional relevant transport coefficient in this case is the shear relaxation time, $\tau_\pi$, which we parametrize as:
\begin{equation} \label{eq:tau_pi_prescription}
    \tau_\pi = c_\pi \frac{\eta}{c_s^2 (\mathrm{e} + \mathrm{p})}.
\end{equation}
Causality of transverse perturbations around global equilibrium requires, in the minimal Israel–Stewart model, that \cite{Pu:2009fj,hiscock1983stability}
\begin{equation} \label{eq:causality_IS}
    \tau_\pi \geq \frac{\eta}{\mathrm{e} + \mathrm{p}} \quad \Rightarrow \quad c_\pi \geq c_s^2.
\end{equation}

As shown in Sec.~\ref{sec:mapping}, in the linear regime the BDNK theory can be recast in the form of a Israel–Stewart theory, with $\tau_Q = -\ell_{Q\pi}$ and all other second-order transport coefficients set to zero. In this case, analogously to Eq.~\eqref{eq:tau_pi_prescription}, we set
\begin{equation} \label{eq:tau_Q_prescription}
    \tau_Q = c_Q \frac{\eta}{c_s^2 (\mathrm{e} + \mathrm{p})} = -\ell_{Q\pi}.
\end{equation}
Causality of transverse perturbations around global equilibrium requires, in the BDNK theory, that \cite{Hoult:2020eho}
\begin{equation} \label{eq:causality_BDNK}
    \tau_Q \geq \frac{\eta}{\mathrm{e} + \mathrm{p}} \quad \Rightarrow \quad c_Q \geq c_s^2.
\end{equation}
Together, prescriptions \eqref{eq:eta_prescription}, \eqref{eq:tau_pi_prescription}, and \eqref{eq:tau_Q_prescription} imply that the redshifted relaxation times $\tau_{\pi,Q} e^{-\nu/2} = c_{\pi,Q} t_\eta$ are constant throughout the star. This property will prove convenient in what follows.

Table \ref{tab:theories} summarizes the prescriptions adopted for the transport coefficients in the different theories considered in this work.

\begin{table}
\centering
\begin{tabular}{lccc}
\hline
Hydro model & Nontrivial coefficients & Prescription \\
\hline
Navier-Stokes  & $\eta$  & Eq.~\eqref{eq:eta_prescription} \\
minimal Israel-Stewart &  $\eta$, $\tau_\pi$ & Eqs.~\eqref{eq:eta_prescription}, \eqref{eq:tau_pi_prescription}\\
BDNK  & $\eta$, $\tau_Q = -\ell_{Q\pi}$ & Eqs.~\eqref{eq:eta_prescription}, \eqref{eq:tau_Q_prescription}  \\
\hline
\end{tabular}
\caption{Hydrodynamic models considered in this work, expressed as particular limits of Israel-Stewart theory in the linear axial sector, cf.~Eq.~\eqref{eq:axial_const_relations}. 
For each model, we list the relevant transport coefficients that are nontrivial in this representation and the corresponding prescriptions adopted in this work.}
\label{tab:theories}
\end{table}

%===========================================================

\section{Axial perturbations of dissipative stars}
\label{sec:axial-pert}

In this section, we introduce the essential tools to describe axial perturbations of viscous stars \cite{Redondo-Yuste:2024vdb}, together with the boundary conditions relevant to (i) the quasinormal mode problem (free oscillations), (ii) the response to an external gravitomagnetic tidal field, and (iii) the scattering of axial gravitational waves.

%------------------------------------------------------

\subsection{Background configuration}

We consider linear perturbations of a static, spherically symmetric star. The background spacetime is described by the line element
\begin{equation}
    ds^2_{(0)} = - e^{\nu(r)} dt^2 + e^{\lambda(r)} dr^2 + r^2 (d\theta^2 + \sin^2\theta d\phi^2)
\end{equation}
and is sourced by a perfect fluid with energy-momentum tensor
\begin{equation}
    T^{\mu\nu}_{(0)} = \mathrm{e}_{(0)} u^\mu_{(0)} u^\nu_{(0)} + \mathrm{p}_{(0)} \Delta^{\mu\nu}_{(0)},
\end{equation}
where $u^\mu_{(0)} = e^{-\nu/2}\delta^\mu_0$, $\mathrm{p}_{(0)}$ and $\mathrm{e}_{(0)}$ are the equilibrium pressure and energy density, and, from here on, we shall omit the subscript $(0)$ on background quantities. The dissipative currents vanish at the background level. The metric functions and the fluid profiles are determined by the Tolman--Oppenheimer--Volkoff (TOV) equations~\cite{Tolman:1939jz,Oppenheimer:1939ne},
\begin{subequations}
\label{eq:TOV}
\begin{align}
m' &= 4\pi r^2 \mathrm{e},\\
\nu' &= 2 \frac{m +4 \pi r^3 \mathrm{p}}{r (r-2m)},\\
\mathrm{p}' &= -\frac{1}{2}\,(\mathrm{e}+\mathrm{p})\,\nu' ,
\end{align}
\end{subequations}
with $m(r) \equiv \frac{r}{2}(1-e^{-\lambda})$ and primes denoting radial derivatives. The system of equations is closed by an equation of state (see Sec.~\ref{sec:eos-transp}) and integrated numerically, subject to the boundary conditions $m(0) = 0$ and $\lim_{r\to\infty} \nu(r) = 0$. For each central pressure $p_c = \mathrm{p}(0)$, an equilibrium stellar configuration is obtained by integrating the TOV equations outward from the center until $r=R$ such that $\mathrm{p}(R)=0$. The corresponding mass is $M = m(R)$.

%------------------------------------------------------

\subsection{Perturbation variables} \label{sec:pertvars}

Axial (odd-parity) metric perturbations are decomposed into axial vector spherical harmonics and their associated tensor harmonics\footnote{For the case of polar (even-parity) perturbations of viscous stars, see, e.g., Refs.~\cite{Caballero:2025omv,Mendes:2025oib,Keeble:2026bzo,Katagiri:2026jgp, Ghosh:2026ldg}.}. We define the axial vector harmonics as
\begin{equation}
X_A = \left(-\frac{1}{\sin\theta} \partial_\phi , \sin\theta \,\partial_\theta\right) Y_{\ell {\rm m}}(\theta,\phi) ,
\quad A \in (\theta,\phi) ,
\label{eq:vector_harmonics}
\end{equation}
and the corresponding odd-parity tensor harmonics as $\nabla_{(A}X_{B)} = \tfrac{1}{2}(\nabla_{A}X_{B} + \nabla_{B}X_{A})$, where $\nabla_A$ denotes the covariant derivative compatible with the metric on the unit two-sphere. In the Regge--Wheeler gauge~\cite{Regge:1957td,Thorne1969}, the axial metric perturbations in the frequency domain are specified by two radial functions, $h_0(r)$ and $h_1(r)$, according to
\begin{equation}
\delta g_{tA} = h_0(r)\, e^{-i\omega t} X_A , \qquad
\delta g_{rA} = h_1(r)\, e^{-i\omega t} X_A ,
\label{eq:metric_pert}
\end{equation}
while the fluid and dissipative currents are parametrized as
\begin{align}
\delta u_{A} &= e^{\nu/2}\, U(r)\, e^{-i\omega t} X_A , &
Q_{A} &= -e^{-\nu/2} q(r)\, e^{-i\omega t} X_A , \nonumber\\
\pi_{rA} &= \pi_1(r)\, e^{-i\omega t} X_A , &
\pi_{AB} &= \pi_2(r)\, e^{-i\omega t} \nabla_{(A}X_{B)} .
\label{eq:matter_pert}
\end{align}
Note that the orthogonality condition $u^\mu \pi_{\mu\nu}=0$ enforces $\pi_{tA}=0$ at linear order. As discussed in Sec.~\ref{sec:mapping}, since $\Pi$ and $\mathcal{A}_e$ are scalars under rotations, they do not contribute to the axial sector, and the only relevant dissipative degrees of freedom are the shear stress---through the amplitudes $\pi_1$ and $\pi_2$---and the heat flux---through $q$. We also introduce the variable
\begin{equation}
    Z \equiv e^{\nu} U - h_0,
\end{equation}
which is related to the coordinate angular velocity ($\delta u^A = e^{-\nu/2} (Z/r^2) e^{-i\omega t} X^A$) and differs from $U$ by the contribution of frame dragging. Some perturbation equations take a more compact form when expressed in terms of $Z$.

%------------------------------------------------------

\subsection{Einstein field equations}

The perturbation equations governing the dynamics are obtained by linearizing Eqs.~\eqref{eq:EFE}, \eqref{eq:hydro-EoM-umu}, and \eqref{eq:axial_const_relations} about the equilibrium stellar background (see also Refs.~\cite{Redondo-Yuste:2024vdb,Bussieres:2026rnz,Katagiri:2026jgp}).
The $(AB)$ projection of Eq.~\eqref{eq:EFE} yields the algebraic equation
\begin{equation}
h_0 = \frac{i e^{\nu-\lambda}}{2\omega}
\left[ 2 h_1' - (\lambda'-\nu') h_1 - 16\pi  e^{\lambda} \pi_2 \right] ,
\label{eq:h0_rule}
\end{equation}
which can be used to eliminate $h_0$ throughout. 
Introducing the Regge-Wheeler function $\psi$ and the tortoise coordinate $r_*$ as
\begin{equation}
\psi \equiv \frac{e^{(\nu-\lambda)/2}}{r}\, h_1 , \qquad
\frac{dr_*}{dr} = e^{(\lambda-\nu)/2} ,
\label{eq:RW_function}
\end{equation}
the $(rA)$ component of Eq.~\eqref{eq:EFE} can be brought to the form of a Regge-Wheeler equation sourced by the shear stress,
\begin{align}
\frac{d^2\psi}{dr_*^2} + \left[\omega^2 - V(r)\right]\psi = -8\pi e^{(3\nu-\lambda)/2}
  \left[\frac{2\pi_1}{r}  \right.\nonumber \\ 
  \left. + \left(2 - r\nu'\right)\frac{\pi_2}{r^2} - \frac{\pi'_2}{r}
  \,\right] ,
\label{eq:RW_sourced}
\end{align}
with the standard axial potential
\begin{equation}
V(r) = e^{\nu}\left[\frac{\ell(\ell+1)}{r^2} - \frac{6m}{r^3}
       + 4\pi (\mathrm{e}-\mathrm{p}) \,\right] .
\label{eq:RW_potential}
\end{equation}
Thus the gravitational perturbations are driven by the shear stress. Outside the star, Eq.~\eqref{eq:RW_sourced} reduces to the vacuum Regge-Wheeler equation.

%------------------------------------------------------

\subsection{Constitutive relations}

In this section, we present the linearized form of the constitutive relations \eqref{eq:axial_const_relations} for the $\ell_{\pi Q} = 0$ case. This restriction is adopted primarily for simplicity of presentation, since it simplifies the equations and is sufficient to encompass all models listed in Table~\ref{tab:theories}.

From Eq.~\eqref{eq:axial_IS_pi}, we obtain the algebraic relations 
\begin{subequations}
\label{eq:pi_of_Z}
\begin{align}
\label{eq:pi1_of_Z}
\pi_1  &= \eta_\star\, e^{-\nu/2} 
\left[ i\omega h_1 - r^{2}\left(Z/r^{2}\right)'  \right] , \\
\pi_2 &= - 2 \eta_\star e^{-\nu/2}Z ,
\label{eq:pi2_of_Z}
\end{align}
\end{subequations}
where we defined
\begin{eqnarray} \label{eq:eta_star}
    \eta_\star \equiv \frac{\eta}{1-i \omega \tau_\pi e^{-\nu/2}}.
\end{eqnarray}
Substituting Eqs.~\eqref{eq:pi_of_Z} into Eq.~\eqref{eq:RW_sourced} we obtain the final form of the sourced Regge-Wheeler equation, 
\begin{equation} \label{eq:RW_sourced_2}
\frac{d^2\psi}{dr_*^2}+(\omega^2 - V) \psi = \mathcal{S}_{\psi} + \mathcal{S}_{Z},
\end{equation}
with
\begin{equation}
\mathcal{S}_\psi = -16\pi i\omega \eta_\star e^{\nu/2}\,\psi ,
\quad
\mathcal{S}_{Z}=-\frac{8\pi e^{\nu-\lambda/2}}{r}
   (2\eta_\star'+\nu'\eta_\star) Z.
\label{eq:RW_sources}
\end{equation}

Now, from Eq.~\eqref{eq:axial_IS_Q} we obtain 
\begin{equation} \label{eq:final_q}
    q = -\frac{i\omega e^{\nu/2}  \ell_{Q\pi} (\mathrm{e}+ \mathrm{p})U}{1-i\omega e^{-\nu/2} (\tau_Q + \ell_{Q\pi})}.
\end{equation}
Thus, due to the symmetries imposed, the heat flux couples to the fluid motion only when $\ell_{Q\pi}\neq 0$. In the Navier-Stokes limit, the heat flux vanishes ($q=0$), whereas in minimal Israel-Stewart theory, it simply relaxes toward its zero-equilibrium value.

%------------------------------------------------------

\subsection{Momentum conservation equation}

For axial perturbations, Eq.~\eqref{eq:hydro-EoM-umu} yields
\begin{align}
\label{eq:axial_euler}
i\omega\,(\mathrm{e}+\mathrm{p})\, U
= & \frac{e^{-(\lambda+\nu)/2}}{r^2}
  \left(r^{2} e^{(\nu-\lambda)/2} \pi_1 \right)'
   \nonumber \\
  -& \frac{(\ell-1)(\ell+2)}{2r^{2}} \pi_2 + i\omega e^{-\nu} q.
\end{align}
Substituting the constitutive relations \eqref{eq:pi_of_Z} and \eqref{eq:final_q} into this expression, it can be cast as a second-order differential equation for $U$, schematically of the form $U'' = U''(U',U,\psi',\psi)$, or, alternatively, for $Z$, $Z''=Z''(Z',Z,\psi',\psi)$. Together with the sourced Regge--Wheeler equation \eqref{eq:RW_sourced_2}, this yields a coupled fourth-order differential system for the perturbation variables $(\psi,U)$ or $(\psi,Z)$.

Notice that, in the absence of dissipation (i.e., for a perfect fluid), Eq.~\eqref{eq:axial_euler} reduces to $\omega U = 0$, which corresponds to a stationary differential rotation. In this same limit, $\psi$ obeys the homogeneous Regge-Wheeler equation, which determines the axial spectrum, consisting exclusively of spacetime, or $w$-,
modes~\cite{Chandrasekhar:1991fi,Kokkotas1992,Kokkotas1994,Nollert:1999ji,Kokkotas:1999bd}.

%------------------------------------------------------

\subsection{QNM boundary conditions and numerical strategy} \label{sec:qnm}

The stellar quasinormal mode (QNM) problem is defined by imposing regularity at the stellar center and outgoing boundary conditions at spatial infinity. Near the origin, regular solutions behave as $\psi \approx \psi_0 r^{\ell +1}$ and $Z \approx Z_0 r^{\ell + 1}$, where $\psi_0$ and $Z_0$ are arbitrary constants, parameterizing a two-dimensional space of regular solutions. 

At the stellar surface, we additionally impose the zero-traction condition
$T_{\mu\nu}n^\nu|_{r=R}=0$, where $n^\nu$ is the unit normal to the surface. For the axial perturbations considered here, this condition reduces to $\pi_1(R)=0$, which is satisfied provided that $\eta(R)=0$ and the perturbation variables $Z$ and $\psi$ remain regular at the stellar surface. When transport coefficients are prescribed as in Sec.~\ref{sec:eos-transp}, regularity at the stellar surface fixes $Z'(R)$ in terms of $Z(R)$ and $\psi(R)$. At spatial infinity, the solution must be outgoing, so that $\psi \sim e^{i\omega r_*}$ as $r\to\infty$.

For a given, arbitrary $\omega$, the boundary conditions at the stellar center and surface typically determine a unique solution---up to an overall,  physically irrelevant, normalization factor. When extended into the exterior, this solution will generally contain both ingoing and outgoing wave components. Purely outgoing behavior at spatial infinity is achieved only for a discrete set of frequencies, of the so-called quasinormal modes.

Numerically, we determine the QNMs as follows. We integrate the perturbation equations outward from $r\approx 0$ and inward from $r\approx R$, imposing the corresponding regularity conditions at each boundary. The two solutions are then matched at an intermediate radius $r_m\in(0,R)$ by requiring continuity of $(\psi,\psi',Z,Z')$. The exterior solution is obtained from Leaver's continued-fraction method \cite{Leaver:1985ax} with the improvement suggested by Nollert \cite{Nollert:1993zz}, which enhances the reliability of the method for modes with large imaginary parts. We cross-check the exterior integration by independently solving the vacuum Regge-Wheeler equation along a contour rotated into the complex $r$-plane~\cite{Anderson1992,Andersson:1992scr}. The two methods yield consistent values for the QNM frequencies reported here.

%------------------------------------------------------

\subsubsection{Cowling-type approximation}
\label{sec:cowling}

As we will see in Sec.~\ref{sec:viscous_modes}, much insight into the nature of viscous modes is gained by neglecting the perturbations of the spacetime geometry and retaining only the fluid degrees of freedom. In the context of stellar oscillations this is called the relativistic Cowling approximation~\cite{Cowling:1941nqk,LindblomSplinter1990}. In the present context, the problem reduces to a single homogeneous second-order equation:
\begin{align}
0 =& \left[ \eta_\star r^{4} e^{-\lambda/2}
       \left(\frac{Z}{r^{2}}\right)' \right]'
- (\ell-1)(\ell+2) \eta_\star e^{\lambda/2} Z \nonumber \\
+& i\omega \frac{1-i \omega\tau_Q e^{-\nu/2}}{1-i\omega(\tau_Q+\ell_{Q\pi})e^{-\nu/2}} (\mathrm{e}+\mathrm{p}) r^2 e^{(\lambda-\nu)/2} Z ,
\label{eq:cowling_master}
\end{align}
where $\eta_\star$ is defined in Eq.~\eqref{eq:eta_star} and we considered, as before, that $\ell_{\pi Q}=0$. The problem's domain is restricted to $0\leq r \leq R$, with regularity boundary conditions imposed at the stellar center and surface. 

In Appendix~\ref{ap:residue}, we show that computing the axial mode frequencies in this Cowling-type approximation is considerably simpler than in the full problem, as it reduces to finding the zeros of a residue that is significantly better behaved numerically. 

%------------------------------------------------------

\subsection{External tidal forcing and magnetic Love number} \label{sec:tide}

The formalism of axial perturbations described above also enables us to investigate the star's response to an externally applied, slowly varying gravitomagnetic tidal field, codified in the star's magnetic tidal Love numbers (cf.~Refs.~\cite{Binnington:2009bb,Damour:2009vw} for the case of adiabatic tides). 

We consider that the star belongs to a wide binary system and is tidally deformed by its companion, so that the perturbation frequency $\omega$ is proportional to the orbital frequency. 
We further assume that the orbital timescale is much longer than both the star's dynamical timescale and any relevant microscopic relaxation timescale, and therefore work to leading order in $\omega$. For the tidal analysis, we also assume the shear viscosity $\eta$ to be small, while retaining the possibility that the associated diffusive frequency, $\eta/[(\mathrm{e}+\mathrm{p})R^2]$, may be comparable to the tidal frequency $\omega$. In other words, we retain terms to leading order in both $\eta$ and $\omega$, treating them as quantities of the same formal order.

The transport coefficients $\tau_\pi$ and $\tau_Q$ enter the perturbation equations only through combinations such as $\omega\tau_\pi$ and $\omega\tau_Q$. Since these coefficients are assumed to scale linearly with the shear viscosity [cf.~Eqs.~\eqref{eq:tau_pi_prescription} and \eqref{eq:tau_Q_prescription}], such contributions are formally of second order in our expansion and can therefore be neglected. Consequently, the different dissipative hydrodynamic theories considered here yield identical equations at the order retained for the tidal analysis. 

Substituting the constitutive relations \eqref{eq:pi_of_Z} into Eq.~\eqref{eq:axial_euler}, and retaining only terms linear in $\omega$ and $\eta$, we obtain
\begin{align}
\left[ \eta r^4 e^{-\lambda/2} \left( \frac{Z}{r^2} \right)' \right]'
 - (\ell-1)(\ell+2) \eta e^{\lambda/2} Z \nonumber \\
 + i\omega (\mathrm{e}+\mathrm{p}) r^2 e^{(\lambda-\nu)/2} ( Z + h_0 ) = 0 .
\label{eq:tidal-Z}
\end{align}
Note that this expression has the same form as Eq.~\eqref{eq:cowling_master} in the Navier-Stokes limit, but with an additional driving term proportional to $h_0$, which can be associated with the tidal field.

For the gravitational degree of freedom, it is more convenient in this case to work with $h_0$ rather than $h_1$ (or $\psi$), since the outer boundary conditions for the tidal problem are naturally expressed in terms of this variable. A suitable equation for $h_0$ follows from the $(tA)$ component of Einstein's equation, which reads, to leading order,
\begin{align}
h_0'' & - 4\pi r e^\lambda (\mathrm{e}+\mathrm{p}) h_0' - e^{\lambda}\left[ \frac{\ell(\ell+1)}{r^2} \right. \nonumber \\ 
 & \left. - \frac{4m}{r^3} + 8\pi (\mathrm{e}+\mathrm{p}) \right] h_0  = 16\pi e^{\lambda} (\mathrm{e}+\mathrm{p}) Z,
\label{eq:tidal-h0}
\end{align}
with corrections being of second order in $\omega$.
In the exterior vacuum region, this equation simplifies considerably and admits an exact solution of the form \cite{Binnington:2009bb,Landry:2015cva}
\begin{equation} \label{eq:h0ext}
    h_0  = \frac{2 r^{\ell +1}}{3(\ell - 1)\ell} \left[A_\ell - 2  B_\ell\frac{\ell+1}{\ell} K_\ell^\textrm{mag} \left(\frac{2M}{r}\right)^{2\ell + 1} \right] \mathcal{B}_{\ell {\rm m}} , 
\end{equation}
where
\begin{align}
A_\ell &= F(1-\ell, -\ell-2; -2\ell; 2M/r), \\\
B_\ell &= F(\ell-1, \ell+2; 2\ell+2; 2M/r),
\label{eq:tidal-AB}
\end{align}
with $F$ denoting the hypergeometric function \cite{NIST:DLMF}. The growing piece in Eq.~\eqref{eq:h0ext} encodes the applied gravitomagnetic tidal moments (with amplitudes $\mathcal{B}_{\ell {\rm m}}$), while the decaying piece is related to the current multipole moments induced in the star. The quantity $K_\ell^{\rm mag}$ characterizes the body's gravitomagnetic tidal response, from which we define
\begin{equation}
\tilde{k}_\ell^{\rm mag} \equiv \left( \frac{2M}{R}\right)^{2\ell} K_\ell^\textrm{mag},
\label{eq:ktilde-def}
\end{equation}
following the normalization of Ref.~\cite{Landry:2015cva}. 
For a viscous star $\tilde{k}_\ell^{\rm mag}$ will in general be a complex quantity. Its real part characterizes the conservative component of the tidal response (the gravitomagnetic tidal Love numbers) while its imaginary part is associated with dissipation and tidal heating. 

To compute $\tilde{k}_\ell^{\rm mag}$, we proceed as follows. For a given (small) value of $\omega$, we numerically integrate Eqs.~\eqref{eq:tidal-Z} and \eqref{eq:tidal-h0} in $r\in(0,R)$, imposing regularity at the origin and at the stellar surface (as described in Sec.~\ref{sec:qnm}). The resulting solution is unique up to an overall normalization. We then match the interior solution to the exterior one, Eq.~\eqref{eq:h0ext}, by requiring continuity of $h_0$ and its first derivative across the stellar surface. This matching procedure determines $\tilde{k}_\ell^{\rm mag}$ as a function of $\omega$.

\subsection{Scattering of gravitational waves}

As a final application, we apply our formalism to the scattering of gravitational waves by a viscous star, extending the analysis of Ref.~\cite{Boyanov:2024jge} beyond BDNK theory. The interior problem is identical to that described in Sec.~\ref{sec:qnm}, the only difference being the boundary condition imposed at spatial infinity. Rather than imposing a purely outgoing-wave condition, we consider real frequencies, $\omega \in \mathbb{R}$, and write the asymptotic solution as
\begin{equation}
\psi \longrightarrow A_{\rm in}\,e^{-i\omega r_*}
      + A_{\rm out} e^{+i\omega r_*},
\qquad r_*\to\infty ,
\label{eq:scatbc}
\end{equation}
defining the reflection coefficient
\begin{equation}
\mathcal{R}^2(\omega) \equiv \frac{|A_{\rm out}|^{2}}{|A_{\rm in}|^{2}} .
\label{eq:Rdef}
\end{equation}

In practice, we integrate the vacuum Regge–Wheeler equation outward from the stellar surface, $r=R$, using the solution of the interior problem to specify the initial conditions, and continue up to a sufficiently large radius, $r_{\rm max}\sim100R$. At this radius, we estimate the reflection coefficient following \cite{Boyanov:2024jge}
\begin{equation}
    \mathcal{R}^2 = \left| \frac{i \omega \psi(r) + \psi'(r) (1-2M/r)}{i \omega \psi(r) - \psi'(r) (1-2M/r)} \right|_{r=r_{\rm max}}^2.
\end{equation}

A useful representation of the reflection coefficient can be obtained as follows. First, we introduce the quantity $F=\mathrm{Im}(\psi^{*}\frac{d\psi}{dr_*})$, such that $F(0) = 0$ and, by \eqref{eq:scatbc}, $\lim_{r\to \infty} F=\omega\left(|A_{\rm out}|^{2}-|A_{\rm in}|^{2}\right)$. Taking into account that $V$ is real for real $\omega$, it then follows from Eq.~\eqref{eq:RW_sourced_2} that
\begin{equation}
\frac{dF}{d r_*}
=\mathrm{Im} (\psi^{*}\mathcal{S}_{\psi})
+\mathrm{Im} (\psi^{*}\mathcal{S}_{Z}) ,
\end{equation}
which yields, upon integration from $r = 0$ to $r \to \infty$,
\begin{align}
1-\mathcal{R}^2 &= \frac{16\pi}{|A_{\rm in}|^2} \int_{0}^{R}
   e^{\lambda/2} \mathrm{Re}(\eta_\star) |\psi|^{2} dr
\nonumber \\
& - \frac{1}{\omega |A_{\rm in}|^2} \int_{0}^{R}
   e^{(\lambda-\nu)/2}\mathrm{Im}(\psi^{*}\mathcal{S}_{Z})dr.
\label{eq:master}
\end{align}
The first term is positive definite, since $\mathrm{Re}(\eta_\star)>0$, and describes the local attenuation of the wave as it propagates through the viscous medium. It does not involve fluid motion and is sensitive to the shear viscosity through $\eta_\star$, defined in Eq.~\eqref{eq:eta_star}. The second term encodes the dynamical response of the fluid and, in contrast, is not sign definite. This representation cleanly disentangles metric and fluid contributions to the reflectivity.

%=======================================================

\section{Results} \label{sec:results}

Here, we present our main results for axial perturbations of viscous relativistic stars within the Navier–Stokes, minimal Israel–Stewart, and BDNK frameworks (cf. Table~\ref{tab:theories}). In Sec.~\ref{sec:mode_structure}, we investigate the mode structure and elucidate the nature of the new family of viscosity-driven modes that emerges in the spectrum. Section~\ref{sec:kmag} is devoted to the gravitomagnetic tidal response, while Sec.~\ref{sec:gw_scatt} examines the scattering of gravitational waves by viscous stars.

%------------------------------------------------------

\subsection{Elucidating the mode structure} \label{sec:mode_structure}

\begin{figure}
    \centering
    \includegraphics[width=\linewidth]{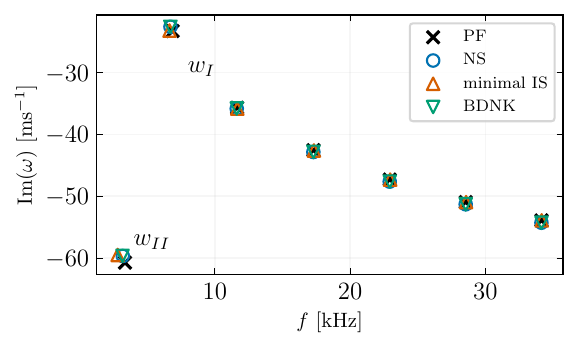}
    \caption{Real ($f=\mathrm{Re}(\omega)/(2\pi)$) versus imaginary parts of the quadrupolar ($\ell=2$) $w$-mode frequencies for a star with compactness $M/R = 0.2$, considering a perfect fluid (PF), Navier-Stokes (NS) with $\eta_c = 3\times 10^{30} \textrm{g/(cm s)}$, minimal Israel-Stewart (IS) with the same central shear viscosity and $c_\pi = 1$, and BDNK with the same central shear viscosity and $c_Q = 1$.}
    \label{fig:wmodes}
\end{figure}

\subsubsection{$w$-modes}

The axial spectrum of a nonrotating perfect-fluid star consists exclusively of curvature modes, known as $w$-modes, which have no Newtonian analogue \cite{Chandrasekhar:1991fi,Kokkotas1992,Kokkotas1994,Nollert:1999ji,Kokkotas:1999bd}. These modes are restored by the curvature of the background spacetime and are typically characterized by high frequencies and short damping times. The $w$-mode spectrum comprises two distinct families, commonly referred to as $w_I$ and $w_{II}$ modes, the latter also known as interface modes due to the localization of their eigenfunctions near the stellar surface \cite{Leins:1993zz,Andersson:1995ez}.

Figure \ref{fig:wmodes} shows the first few $\ell = 2$ $w$-mode frequencies in the complex frequency plane for both perfect-fluid and viscous stars ($M/R = 0.2$), the latter described within Navier-Stokes, minimal Israel-Stewart ($c_\pi = 1$), and BDNK ($c_Q = 1$) frameworks. In all viscous cases, the central shear viscosity is fixed at $\eta_c = 3\times 10^{30} \textrm{g/(cm s)}$. In agreement with Ref.~\cite{Bussieres:2026rnz}, we find percent-level shifts in the frequency and damping time of the fundamental $w_{\mathrm{I}}$-mode (as well as the $w_{\mathrm{II}}$-mode), with the magnitude of these shifts generally decreasing for higher overtones. For shear viscosities within the range expected from microphysical processes in neutron stars \cite{1976ApJ...206..218F,1979ApJ...230..847F,Shternin:2008es,Alford:2017rxf}, these deviations are even smaller.

\subsubsection{Viscous modes} \label{sec:viscous_modes}

For a viscous star, we expect the axial spectrum to be enriched by an additional family of shear-driven modes. Before discussing our numerical results for the full problem, we first explore two simpler settings that provide useful physical insight: perturbations of a homogeneous, infinite fluid and the Cowling-type approximation introduced in Sec.~\ref{sec:cowling}.
\\

\noindent
\textit{Perturbations around a homogeneous fluid}. 
The nature of the axial viscous modes can be understood by establishing a direct analogy with the shear modes of a homogeneous viscous fluid in flat spacetime. 
The latter arise from transverse perturbations, in which the fluid velocity perturbation is orthogonal to the wavevector $\vec{k}$. Within the Israel-Stewart framework with $\ell_{\pi Q}=0$, the corresponding dispersion relations are determined by the roots of the following polynomial \cite{Denicol:2021}
\begin{equation}
\label{eq:disp-rel-transv-cov}
\omega (1 - i \omega \tau_Q)(1 - i \omega \tau_\pi) + \frac{i\eta k^2}{\mathrm{e} + \mathrm{p}} \left[ 1 - i\omega (\ell_{Q\pi}+\tau_Q) \right] =0.
\end{equation}

The transverse sector therefore exhibits different mode structures depending on the hydrodynamic framework. In Navier–Stokes theory ($\tau_\pi = \tau_Q = \ell_{Q\pi} = 0$), it supports a single diffusive mode, with dispersion relation
\begin{equation}
\omega(k) = -\frac{i \eta k^2}{\mathrm{e} + \mathrm{p}}.
\end{equation}
In the BDNK model ($\tau_\pi = 0$, $\ell_{Q\pi} = -\tau_Q$), there are two modes, with
\begin{equation} \label{eq:disp-rel-BDNK}
\omega_\pm(k) = -\frac{i}{2\tau_Q} \left[ 1 \pm \sqrt{1-\frac{4 \tau_Q \eta k^2}{\mathrm{e}+\mathrm{p}}} \right].
\end{equation}
In the small-$k$ limit, the two modes behave as $\omega_-(k) \approx - i\eta k^2/(\mathrm{e} + \mathrm{p}) + O(k^4)$ and $\omega_+(k) \approx -i/\tau_Q + O(k^2)$. The former recovers the Navier–Stokes diffusive mode, which is independent of the relaxation time at leading order, while the latter corresponds to a nonhydrodynamic mode, whose frequency remains finite as $k\to 0$.

Finally, in minimal Israel–Stewart theory ($\ell_{Q\pi} = 0$), the transverse sector contains three modes: one purely damped (nonhydrodynamic) mode with $\omega = -i/\tau_Q$, and two additional modes given by the same dispersion relation \eqref{eq:disp-rel-BDNK} as in the BDNK case, but with $\tau_Q$ replaced by $\tau_\pi$. Notice that in the minimal Israel–Stewart theory, the shear and heat-flux sectors decouple, whereas they are generally coupled in the complete formulation. 

\begin{figure}
    \centering
    \includegraphics[width=\linewidth]{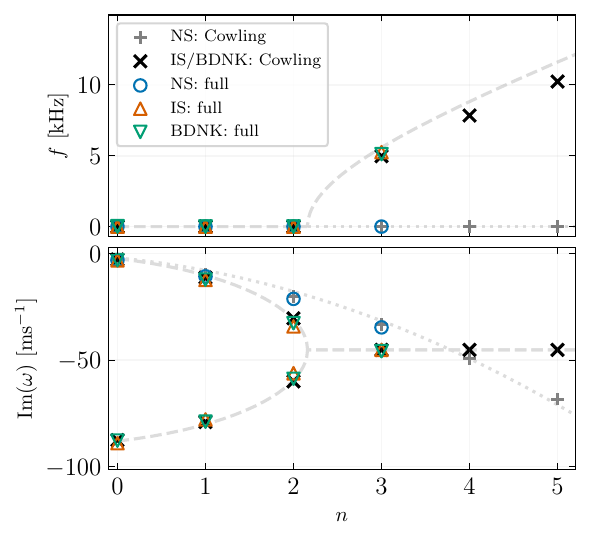}
    \caption{Quadrupolar ($\ell = 2$) viscous axial mode spectrum for a star with compactness $M/R = 0.2$ and central shear viscosity $\eta_c = 3 \times 10^{30} \textrm{g/(cm s)}$, in the Navier-Stokes (NS), minimal Israel-Stewart (IS), and BDNK theories. The real [$f=\mathrm{Re}(\omega)/(2\pi)$] and imaginary parts of the mode frequencies are shown in the upper and lower panels, respectively, as functions of the overtone number $n$. In the IS case, we set $c_\pi = 1$, while in BDNK we set $c_Q = 1$, so that the two theories behave identically in the Cowling-type approximation. Dashed and dotted lines represent the expectation from the continuum toy model within IS/BDNK and NS, respectively.}
    \label{fig:etamodes}
\end{figure}

In Ref.~\cite{Guerrieri:2026jbm}, it was shown that the radial oscillation spectrum of dissipative relativistic stars can be remarkably well approximated by mapping it onto the dispersion relations of a homogeneous fluid in flat spacetime. Here, we show that this correspondence extends to the axial viscous modes. The mapping is implemented as follows: (i) solve Eq.~\eqref{eq:disp-rel-transv-cov} using representative values of the background fluid variables, here evaluated at $r=R/2$; (ii) identify the wavenumber with $k\to k_n=(n+1)\pi/R_\star$, where $R_\star$ is an effective length scale of the order of the stellar radius, which can be adjusted to improve the fit (we take $R_\star\simeq 0.8R$); and (iii) account for gravitational redshift by rescaling the frequencies as $\omega\to e^{\nu(R/2)/2}\omega$. Despite its simplicity, this mapping provides a remarkably accurate description of the axial viscous spectrum, as illustrated by the dashed and dotted curves in Fig.~\ref{fig:etamodes}.
\\

\noindent
\textit{Perturbations in the Cowling-type approximation.}
We now show that the phenomenology discussed above can be recovered within the Cowling-type approximation introduced in Sec.~\ref{sec:cowling}. To this end, we specialize Eq.~\eqref{eq:cowling_master} to the hydrodynamic models and transport prescriptions adopted in this work:
\begin{equation*}
\begin{aligned}
&\text{NS:} &&
\tau_\pi=\tau_Q=\ell_{Q\pi}=0,\\
&\text{Minimal IS:} &&
\ell_{Q\pi}=0,\quad \tau_\pi=c_\pi t_\eta e^{\nu/2},\\
&\text{BDNK:} &&
\tau_\pi=0,\quad \tau_Q=-\ell_{Q\pi}
=c_Q t_\eta e^{\nu/2}.
\end{aligned}
\end{equation*}
For all three models, Eq.~\eqref{eq:cowling_master} 
can be cast into the Sturm-Liouville form
\begin{equation}
\left[P\left(\frac{Z}{r^2}\right)'\right]'
+Q\,\frac{Z}{r^2}
+\Lambda S\,\frac{Z}{r^2}=0,
\label{eq:SL}
\end{equation}
with
\begin{align}
P &= \eta r^4 e^{-\lambda/2}, \qquad
Q=-(\ell-1)(\ell+2)\eta r^2 e^{\lambda/2},
\nonumber\\
S &= (\mathrm{e}+\mathrm{p})r^4 e^{(\lambda-\nu)/2},
\label{eq:SL_coeffs}
\end{align}
and
\begin{equation}
\label{eq:Lambda_def}
\Lambda=i\omega(1-i\omega t_\textrm{visc}),
\quad
t_\textrm{visc}\equiv
\begin{cases}
0, & \text{NS},\\
c_\pi t_\eta, & \text{minimal IS},\\
c_Q t_\eta, & \text{BDNK}.
\end{cases}
\end{equation}
Thus, the entire frequency dependence of the perturbation 
equation is encapsulated in the eigenvalue $\Lambda$, 
while the dependence on the hydrodynamic formulation 
enters exclusively through $t_\textrm{visc}$. In particular, 
minimal Israel-Stewart and BDNK theories predict identical 
viscous spectra within the Cowling-type approximation when $c_\pi=c_Q$ (differences appear when metric perturbations are included).

Since $P$ and $S$ are strictly positive in the stellar interior and $Q\leq 0$ for $\ell\geq 2$, the corresponding Sturm-Liouville eigenvalue problem admits a sequence of real, simple, ordered and positive eigenvalues $\Lambda_n$ 
\cite{zettl2005sturm}. The mode frequencies can then be obtained analytically by inverting Eq.~\eqref{eq:Lambda_def}. For $t_\textrm{visc}\neq 0$, each eigenvalue yields two frequencies,
\begin{equation}
\omega_n^\pm=-\frac{i}{2t_\textrm{visc}}
\left[1\pm\sqrt{1-4t_\textrm{visc}\Lambda_n}\right],
\label{eq:cowling_quadratic}
\end{equation}
while in Navier-Stokes theory one simply obtains $\omega_n=-i\Lambda_n$. Remarkably, Eq.~\eqref{eq:cowling_quadratic} has precisely the same structure as the dispersion relation of shear modes 
in a homogeneous fluid, Eq.~\eqref{eq:disp-rel-BDNK}.

For $4t_\textrm{visc}\Lambda_n<1$, both frequencies are purely imaginary. The solution $\omega_n^-$ corresponds to the hydrodynamic shear-diffusion branch, which recovers the Navier-Stokes prediction as $t_\textrm{visc}\to 0$, while $\omega_n^+$ corresponds to the nonhydrodynamic relaxation branch, whose frequency diverges in this limit. The two branches merge at $4t_\textrm{visc}\Lambda_n=1$ and, beyond this point, become pairs of propagating, damped shear modes with
\begin{equation}
\mathrm{Im}(\omega_n)=-\frac{1}{2t_\textrm{visc}},
\quad
\mathrm{Re}(\omega_n)=\pm\sqrt{
\frac{\Lambda_n}{t_\textrm{visc}}
-\frac{1}{4t_\textrm{visc}^2}},
\label{eq:collided_pair}
\end{equation}
with the damping rate being independent of $n$.

Since $P$ and $Q$ in Eq.~\eqref{eq:SL_coeffs} are  directly proportional to $\eta$, while $S$ is independent of it, a uniform rescaling of the shear viscosity, $\eta\to c\eta$, leads to a corresponding rescaling of the eigenvalues, $\Lambda_n\to c\Lambda_n$. With the viscosity prescription adopted in this work, Eq.~\eqref{eq:eta_prescription}, we can therefore write
\begin{equation}
\Lambda_n = t_\eta\, \mu_n ,
\label{eq:Lambda_scaling}
\end{equation}
where $\mu_n$ depends only on the background stellar configuration and the multipole number $\ell$. Since both $\Lambda_n$ and $t_\textrm{visc}$ increase linearly with the shear viscosity, the condition $4t_\textrm{visc}\Lambda_n>1$ is satisfied for progressively smaller values of $n$ as the viscosity increases. Thus, for sufficiently large shear viscosities, even the fundamental mode ($n=0$) becomes propagating in Israel-Stewart and BDNK theories.

The features described above hold exactly only in the Cowling-type approximation and for the specific prescriptions adopted for $\tau_\pi$, $\tau_Q$, and $\ell_{Q\pi}$. Nevertheless, we expect them to persist, at least qualitatively, when gravitational-wave coupling is included and more general choices of transport coefficients are considered.  We now test these expectations against our full numerical results.
\\

\noindent
\textit{Numerical results for the coupled system.} 
As a representative example, we consider the same stellar configuration and transport coefficients as in Fig.~\ref{fig:wmodes}: $M/R=0.2$, 
$\eta_c=3\times10^{30}\,\textrm{g/(cm\,s)}$, and $c_\pi=c_Q=1$. With this choice, minimal Israel-Stewart and BDNK theories predict identical viscous-mode frequencies in the Cowling-type approximation. Figure~\ref{fig:etamodes} shows the 
resulting spectrum for quadrupolar ($\ell=2$) perturbations.

As discussed in Appendix \ref{ap:residue}, computing the viscous modes in the full problem is numerically challenging, particularly for large overtone numbers $n$. For the configuration considered here, we have been able to compute the coupled viscous modes up to $n=3$. Notably, their frequencies are well reproduced by the Cowling-type approximation, which is considerably simpler to solve numerically. The estimates obtained from the homogeneous-fluid dispersion relations also provide a good approximation to the viscous spectrum.

In agreement with the preceding analysis, Fig.~\ref{fig:etamodes} shows that the Navier-Stokes viscous spectrum consists entirely of purely diffusive modes, whose damping rates increase with the overtone number.
Minimal Israel-Stewart\footnote{In the Israel-Stewart case, we also find numerical evidence for an additional family of modes whose frequencies lie close to that of the fundamental nonhydrodynamic mode predicted by the Cowling-type approximation. Given their strong damping, we do not investigate these modes further in this work.} and BDNK theories, on the other hand, feature two purely damped modes for each overtone with $n\leq 2$: a long-lived hydrodynamic mode and a short-lived nonhydrodynamic mode. The Cowling-type approximation predicts that, for $n\geq 3$, these two branches merge into pairs of propagating modes with a common damping rate, given by Eq.~\eqref{eq:collided_pair}, 
$\mathrm{Im}(\omega)=-1/(2t_\eta)
\simeq -45.2\,\textrm{ms}^{-1}$. 
The emergence of propagating modes at $n=3$ and their damping rates are well reproduced by the full numerical solution.

These results establish that the main properties of the axial viscous spectrum can be understood in terms of the shear modes of a relativistic fluid, with the coupling to spacetime perturbations introducing comparatively small corrections for the configuration considered here.
\\

\noindent \textit{Fundamental viscous mode.}
Having established the accuracy of the Cowling-type approximation, we employ it to investigate the dependence of the fundamental viscous mode on the transport coefficients. In particular, we examine its transition from purely diffusive to propagating behavior as the 
shear viscosity and the additional timescales introduced in Israel-Stewart and BDNK theories change.

\begin{figure}
    \centering
    \includegraphics[width=\linewidth]{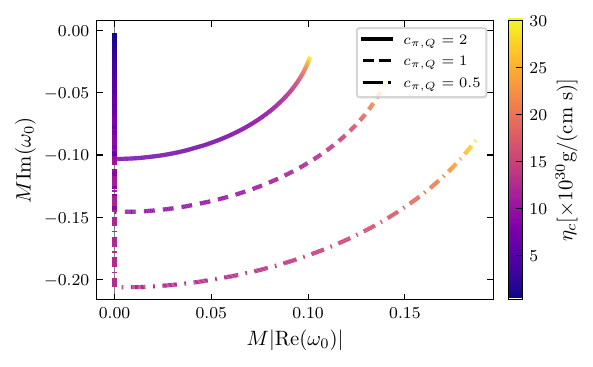}
    \caption{Real versus imaginary part of the fundamental ($n=0$) quadrupolar ($\ell =2$) hydrodynamic viscous mode frequency of a star with $M/R = 0.2$ in IS/BDNK theories, within the Cowling-type approximation, as the central shear viscosity (and thus $t_\eta$) increases. The three curves correspond to $c_\pi, c_Q =t_\mathrm{visc}/t_\eta \in (0.5, 1, 2)$. In each case there is a critical value of $\eta_c$ such that the $n=0$ mode becomes propagating.}
    \label{fig:Cowling1}
\end{figure}

This behavior is illustrated in Fig.~\ref{fig:Cowling1}, where we display the imaginary part of the frequency of the fundamental viscous mode against the absolute value of its real part. Each curve corresponds to a different value of $c_{\pi,Q}$, with the central shear viscosity $\eta_c$ varying along the curve. For small shear viscosities, the mode is purely diffusive and its frequency lies on the imaginary axis. As the shear viscosity increases, the frequency eventually departs from the imaginary axis, signaling the transition to propagating behavior. From Eqs.~\eqref{eq:cowling_quadratic} and 
\eqref{eq:Lambda_scaling}, the condition for this transition reads
\begin{equation}
    4c_{\pi,Q}t_\eta^2\mu_0=1,
    \label{eq:critical_universality}
\end{equation}
where $c_{\pi,Q}$ denotes $c_\pi$ in Israel-Stewart theory and $c_Q$ in BDNK theory. Thus, the critical shear viscosity at which the fundamental mode becomes propagating scales as $c_{\pi,Q}^{-1/2}$, in agreement with the results shown in Fig.~\ref{fig:Cowling1}.
In the limit $\eta \to \infty$ at fixed $c_{\pi,Q}$, Eq.~\eqref{eq:collided_pair} implies that $\textrm{Im}(\omega_n) \to 0$ and $\textrm{Re}(\omega_n) \to \pm \sqrt{\mu_n/c_{\pi,Q}}$. Thus, extending the curves in Fig.~\ref{fig:Cowling1} to larger viscosities would lead the modes to approach the real-frequency axis, and the fluid to approach an elastic regime \cite{Schumaker1983,Samuelsson:2006tt}.

The emergence of propagating shear modes signals a qualitative departure from Navier-Stokes dynamics. When this transition occurs for the fundamental mode, even the longest-lived viscous perturbations become sensitive to the transient dissipative dynamics of the fluid. The conditions under which hydrodynamic universality can be realized in the axial sector are further discussed in Sec.~\ref{sec:breakdown}.

\subsection{Gravitomagnetic tidal response} \label{sec:kmag}

We now turn to the computation of the quadrupolar gravitomagnetic Love number of a viscous star, working in the small-frequency, small-viscosity regime described in Sec.~\ref{sec:tide}. We recall that in this regime all the hydrodynamic theories considered here yield identical predictions.

For a nonrotating perfect-fluid star subject to a static (adiabatic) external tidal field, gravitomagnetic Love numbers have been computed, e.g., in Refs.~\cite{Binnington:2009bb,Damour:2009vw,Landry:2015cva}. The result depends sensitively on the assumptions made about the fluid motion. In the strictly static limit ($\omega = 0$), Eq.~\eqref{eq:axial_euler} reduces to $\omega U = 0$, which is identically satisfied. Consequently, the fluid velocity perturbation is not determined by the Euler equation, and one could in principle have the freedom to choose, e.g., a static configuration, characterized by $\delta u^A = 0$ (or $Z = 0$), or an irrotational one, characterized by $\delta u_A = 0$ (or $U = 0$)\footnote{Note that the vorticity tensor, $\varpi_{\mu\nu} = \tfrac{1}{2}\Delta_\mu^\alpha \Delta_\nu^\beta (\nabla_{\alpha} u_{\beta} - \nabla_{\beta} u_{\alpha})$, vanishes at the linear level if $U=0$.}. However, as argued by Landry and Poisson \cite{Landry:2015cva}, conservation of circulation requires that a perturbed perfect fluid initially in an irrotational state remains irrotational, thereby favoring the $U=0$ prescription. The same conclusion naturally follows from the finite-frequency equations, which select $U = 0$ in the perfect-fluid limit for any $\omega \neq 0$. 
Here we examine how the tidal response function departs from the irrotational limit as viscosity is turned on. 

\begin{figure}
    \centering
    \includegraphics[width=\linewidth]{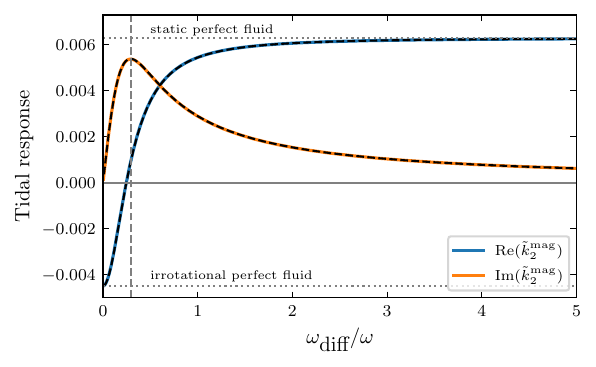}
    \caption{Real and imaginary parts of the quadrupolar ($\ell =2$) gravitomagnetic tidal response $\tilde{k}_2^\mathrm{mag}$ for a star with $M/R = 0.2$, as a function of $\omega_\textrm{diff}/\omega$. The horizontal dotted lines indicate the irrotational and static Love numbers of a perfect fluid, while the vertical line marks $\omega_{\rm diff}/\Lambda_0^{\rm full}$, with $\Lambda_0^{\rm full} = i\omega_0$ the fundamental Navier-Stokes viscous-mode eigenvalue. The black dashed curves show the predictions of the fitting model given by Eq.~\eqref{eq:fit}.}
    \label{fig:tidal_response}
\end{figure}

Figure \ref{fig:tidal_response} shows the real and imaginary parts of the $\ell = 2$ gravitomagnetic tidal response $\tilde{k}_2^\textrm{mag}$ [cf.~Eq.~\eqref{eq:ktilde-def}], for a star with $M/R = 0.2$, as a function of the ratio $\omega_\textrm{diff}/\omega$, where we define a characteristic viscous diffusion frequency
$$
\omega_\textrm{diff} \equiv \eta_c/[R^2 (\mathrm{e}_c+\mathrm{p}_c)].
$$
Dotted horizontal lines indicate the two perfect-fluid values obtained under the static ($\tilde{k}_2^\textrm{mag,sta} \approx 0.0063$) and irrotational ($\tilde{k}_2^\textrm{mag,irr} \approx - 0.0045$) assumptions \cite{Landry:2015cva}. The vertical line marks $\omega_{\rm diff}/\omega = \omega_{\rm diff}/\Lambda_0^{\rm full} \approx 0.29$, i.e.~the point at which the forcing frequency equals $\Lambda_0^{\rm full} = i\omega_0$, the fundamental Navier-Stokes viscous-mode eigenvalue of the full coupled problem.

Figure \ref{fig:tidal_response} reveals that, for $\omega \gg \omega_\textrm{diff}$ (or $\omega \gg \Lambda_0$), the tidal Love number approaches the irrotational perfect-fluid value: the tidal field varies too rapidly for viscous diffusion to redistribute angular momentum across the star. Conversely, for $\omega \ll \omega_\textrm{diff}$ (or $\omega \ll \Lambda_0$), viscosity efficiently damps differential fluid motion, and the static perfect-fluid value is recovered. 
Between these two real asymptotes, the tidal response is complex, with the imaginary part being maximal near the crossover. 
The full gravitomagnetic response function is very well approximated by a Debye-type ansatz of the form
\begin{equation} \label{eq:fit}
\tilde k_2^{\rm mag, fit}(\omega) =
\frac{\Lambda_0 \tilde k_2^{\rm mag, sta}-\Lambda(\omega)\tilde k_2^{\rm mag, irr}}{\Lambda_0-\Lambda(\omega)},
\end{equation}
with $\Lambda(\omega) = i\omega$, shown as a dashed line in Fig.~\ref{fig:tidal_response}. We motivate this expression in Appendix \ref{ap:Debye}.

The transition from an irrotational to a static tidal response, discussed above, and the accompanying tidal heating, is governed by the interplay between the tidal frequency and the characteristic frequency of the fundamental viscous mode. It is, therefore, a genuinely dynamical tidal response, already captured by our leading-order framework.
Note that the conventional treatment of dynamical tides in neutron stars focuses primarily on the frequency-dependent excitation of stellar oscillation modes, with resonances occurring when the tidal forcing frequency approaches one of the star's natural mode frequencies (see, e.g., Refs.~\cite{Poisson:2020eki,Gupta:2020lnv,Gupta:2023oyy} in the gravitomagnetic sector). Here, instead, the nontrivial frequency-dependent tidal response is dictated by a diffusive mode (with purely imaginary frequency), being of a relaxation rather than a resonant type. 

Although our formalism explicitly neglects terms proportional to $\omega \tau_{\pi,Q}$, and therefore does not differentiate between Navier-Stokes, Israel-Stewart and BDNK theories, the argument presented in Appendix \ref{ap:Debye} to motivate the ansatz \eqref{eq:fit} (and which reproduces remarkably well the gravitomagnetic tidal response in Fig.~\ref{fig:tidal_response}) can, in principle, be extended directly to minimal Israel-Stewart and BDNK. Indeed, in these frameworks, we expect Eq.~\eqref{eq:fit} to remain a good approximation, but with the replacement $\Lambda(\omega) = i\omega + t_\textrm{visc} \omega^2$ [cf.~Eq.~\eqref{eq:Lambda_def}]. This generalization suggests that, while the tidal response should still interpolate between the static and irrotational perfect-fluid limits, its frequency dependence may change qualitatively: the monotonic, relaxational behavior found in Navier–Stokes theory can evolve into a resonance-like response when $\omega t_{\rm visc}$ becomes sufficiently large.

Being controlled by $\Lambda_0 \propto t_\eta$, the crossover frequency is fixed by the shear viscosity. For microphysically realistic values $\eta \sim 10^{18}$--$10^{20}\,{\rm g/(cm\,s)}$ one finds $\Lambda_0/2\pi \sim 10^{-10}$--$10^{-8}\,{\rm Hz}$, some ten orders of magnitude below the gravitational-wave band of terrestrial observatories. A close binary neutron-star system therefore lies deep in the $\omega \gg \Lambda_0$ regime, where the tidal response is essentially irrotational. 
Conversely, we may ask how large an effective shear viscosity would be required for viscous effects to become appreciable. Requiring a one-percent fractional shift in $\tilde{k}_2^{\rm mag}$ at 100 Hz yields $\eta_c \gtrsim 3\times10^{27}{\rm g/(cm \, s)}$. Although these values exceed microphysical estimates by many orders of magnitude, they nevertheless delineate the sensitivity of the gravitomagnetic tidal response to anomalously large dissipative transport, potentially arising from anomalous mechanisms \cite{Kochanek1992}. Note, however, that even the full difference between the static and irrotational perfect-fluid tidal Love numbers has been shown to leave only a small imprint on the gravitational-wave waveform \cite{Akcay:2018yyh}.

\subsection{Scattering of gravitational waves} \label{sec:gw_scatt}

\begin{figure}
    \centering
    \includegraphics[width=\linewidth]{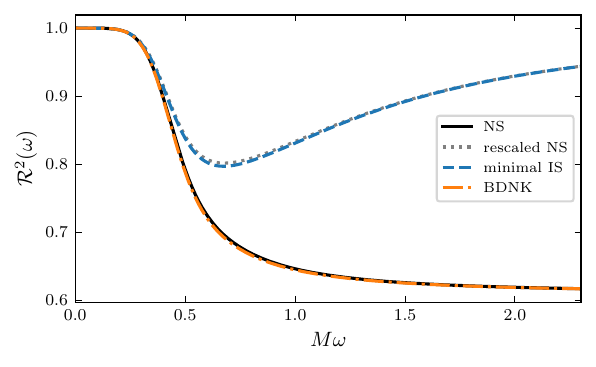}
    \caption{Reflection coefficient $\mathcal{R}^2(\omega)$ as a function of the gravitational-wave frequency, for the scattering of a quadrupolar ($\ell = 2$) axial gravitational wave by a viscous star with $M/R = 0.2$ and central shear viscosity $\eta_c=3\times10^{30} {\rm g/(cm \,s)}$. Results are shown for Navier–Stokes (black solid), minimal Israel–Stewart with $c_\pi=1$ (blue dashed), and BDNK with $c_Q=1$ (orange dot-dashed). The dotted gray curve represents the Navier-Stokes result rescaled as in Eq.~\eqref{eq:R2_relation}, which captures the essential features of the minimal Israel-Stewart model.}
    \label{fig:R2}
\end{figure}

Finally, we investigate the scattering of gravitational waves by a viscous star, previously studied in the BDNK framework in Refs.~\cite{Boyanov:2024jge,Redondo-Yuste:2025ktt}, and investigate the sensitivity of the reflection coefficient \eqref{eq:Rdef} to the hydrodynamic formulation employed. For this purpose, we consider the same stellar configuration and transport coefficients adopted in our analysis of the quasinormal mode spectrum: $M/R=0.2$, $\eta_c=3\times10^{30}\,\textrm{g/(cm\,s)}$, and $c_\pi=c_Q=1$. Figure~\ref{fig:R2} displays the reflection 
coefficient, $\mathcal{R}^2(\omega)$, as a function of the incident gravitational-wave frequency $\omega$, for Navier-Stokes, minimal Israel-Stewart, and BDNK theories.

At low frequencies, the wave interacts only weakly with the star, and $\mathcal{R}^2\approx 1$. As the frequency increases, the fluid develops steeper gradients that lead to stronger absorption. Beyond a certain frequency, however, the three theories exhibit markedly different behaviors. While the Navier–Stokes and BDNK predictions continue to track each other closely, decreasing monotonically towards $\exp(-32\pi \int_0^R \eta e^{\lambda/2} dr) \approx 0.61$ (cf.~Appendix \ref{ap:wkb}), the minimal Israel–Stewart reflectivity reverses course and rises back towards unity.

Interestingly, this conclusion contrasts with what we found for the fluid mode spectrum in Sec.~\ref{sec:mode_structure}. In that case, minimal Israel–Stewart and BDNK yield similar results, which depart from Navier–Stokes at sufficiently high overtones. In the scattering problem, by contrast, Navier–Stokes and BDNK remain in close agreement while Israel–Stewart exhibits a contrasting phenomenology.

The origin of this discrepancy can be traced to the structure of Eq.~\eqref{eq:master}. Neglecting the second term on the right-hand side, which accounts for the coupling between the gravitational wave and the fluid modes, we see that the reflectivity is governed by $\mathrm{Re}(\eta_\star) = \eta/(1+\omega^2 \tau_\pi^2 e^{-\nu})$. For both Navier-Stokes and BDNK, $\eta_\star = \eta$, whereas in minimal Israel–Stewart theory it retains an explicit frequency dependence. 
This frequency dependence is the key distinction: unlike in Navier–Stokes and BDNK, the effective viscosity in minimal Israel–Stewart theory decreases with increasing frequency, suppressing the dissipative contribution to wave absorption.

A complementary perspective can be gained from a WKB-type analysis. 
Dropping the potential $V$ and the fluid source $\mathcal{S}_Z$ in Eq.~\eqref{eq:RW_sourced_2}, we seek solutions of the form $\psi(r_*) \sim e^{i \int^{r_*} k(x) dx}$. Substituting this ansatz into the resulting equation yields the dispersion relation
\begin{equation}
 k(r_*)^{2}=\omega^{2}+16\pi i\omega\eta_\star e^{\nu/2} 
 = \omega^2 \left[ 1 +  \frac{16 \pi i \eta e^{\nu/2}}{\omega(1-i\omega\tau_\pi e^{-\nu/2})}\right].
\label{eq:localdisp}
\end{equation}
In both Navier–Stokes and BDNK, one thus recovers Press's dispersion relation for a viscous medium, $k^2 = \omega^2 (1 + 16\pi i \eta e^{\nu/2}/\omega)$. In Israel-Stewart, however, the high-frequency limit yields instead $k^2 = \omega^2 (1-16\pi\eta e^{\nu}/(\omega^2 \tau_\pi))$, which is precisely the form of Press's dispersion relation for an elastic medium with shear modulus $\mu=\eta e^\nu/\tau_{\pi}$ \cite{Press:1979rd}. 

As shown in Appendix~\ref{ap:wkb}, this WKB-type analysis also yields the approximate relation
\begin{equation} \label{eq:R2_relation}
    \mathcal{R}^2_\textrm{IS}(\omega) \simeq \left[\mathcal{R}^2_\textrm{NS/BDNK}(\omega)\right]^{1/(1+\omega^2 c_\pi^2 t_\eta^2)}
\end{equation}
between the reflectivities, which is shown to fit well the Israel-Stewart curve in Fig.~\ref{fig:R2}.

\section{Breakdown of hydrodynamic universality}
\label{sec:breakdown}

Our analysis of the viscous mode spectrum and the scattering of gravitational waves shows how the realization of hydrodynamic universality depends on the physical process under consideration\footnote{In our analysis of the gravitomagnetic tidal response, we explicitly restricted ourselves to a regime in which all three hydrodynamic formulations are described by the same set of perturbation equations.}. In both cases, deviations from Navier-Stokes theory may become significant when the additional timescales introduced in Israel-Stewart and BDNK theories become comparable to the characteristic timescales of the perturbations. Here, we investigate the extent to which the separation of timescales required for hydrodynamic universality is compatible with the restrictions imposed by causality.

\begin{figure}
    \centering
    \includegraphics[width=\linewidth]{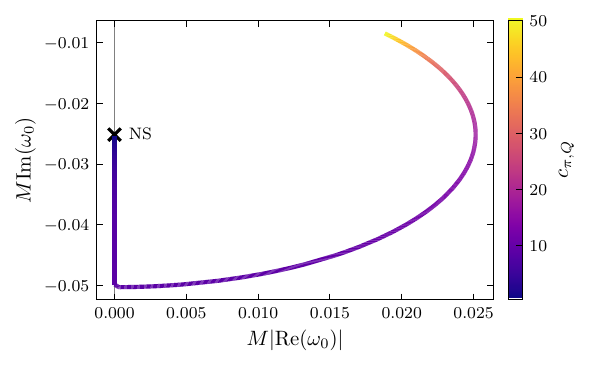}
    \caption{Real versus imaginary part of the fundamental ($n=0$) quadrupolar ($\ell =2$) hydrodynamic viscous mode frequency of a star with $M/R = 0.2$ in IS/BDNK theories, within the Cowling-type approximation, for $\eta_c = 3\times 10^{30} \mathrm{g/(cm\, s)}$ as $c_{\pi,Q}$ increases from its minimum value. }
    \label{fig:Cowling2}
\end{figure}

For the viscous modes, the breakdown of hydrodynamic universality can occur even at fixed shear viscosity, as illustrated in Fig.~\ref{fig:Cowling2}. There, we display the frequency of the fundamental viscous mode in the complex-frequency plane for a fixed central shear viscosity, $\eta_c=3\times10^{30}\,\mathrm{g/(cm\,s)}$, while varying $c_{\pi,Q}$. For simplicity, we perform this analysis within the Cowling-type approximation, in which minimal Israel-Stewart and BDNK theories predict identical viscous mode frequencies as long as $c_\pi=c_Q$. As $c_{\pi,Q}$ increases, the frequency progressively departs from its Navier-Stokes value, and the fundamental mode eventually becomes propagating.

The interpretation of this result, however, is fundamentally different in the two causal formulations. In Israel-Stewart theory, the extent to which hydrodynamic universality is realized depends on the magnitude of the shear relaxation time, which can, in principle, be determined from the underlying microscopic dynamics. In BDNK theory, on the other hand, the additional timescale is associated with the choice of matching conditions rather than with an independent microscopic relaxation process. Its value can therefore be adjusted without modifying the leading-order transport properties of the fluid. As illustrated in Fig.~\ref{fig:Cowling2}, however, different choices of this parameter, encoded in the coefficient $\tau_Q^\star=\tau_Q=-\ell_{Q\pi}$, can lead to qualitatively different predictions for the viscous mode spectrum.

In this sense, the requirement that the predictions of BDNK theory be consistent with hydrodynamic universality effectively imposes an upper bound on the additional timescale introduced through the choice of matching conditions. On the other hand, the very purpose of introducing this timescale is to render the hydrodynamic equations causal and stable, which restricts how small it can be. An important question is then whether these two requirements can always be simultaneously satisfied.

As discussed in Sec.~\ref{sec:eos-transp}, the requirement that the characteristic velocities of transverse perturbations do not exceed the speed of light establishes a lower bound on $c_\pi$ and $c_Q$. For the stellar configuration considered here ($M/R=0.2$), this lower bound is approximately $c_{\pi,Q}\simeq 0.34$. From Eq.~\eqref{eq:critical_universality}, we find that, even when adopting this minimum value, the fundamental viscous mode becomes propagating at a central shear viscosity of approximately $\eta_c\simeq 1.5\times10^{31}\,\mathrm{g/(cm\,s)}$. Beyond this value, no choice of the additional timescale can prevent this qualitative departure from Navier-Stokes dynamics without violating the transverse causality constraint.

Therefore, as the shear viscosity increases, the range of matching prescriptions in BDNK theory compatible with both causality and hydrodynamic universality becomes progressively narrower and may eventually disappear. In contrast to what has been observed for radial oscillations of bulk-viscous stars \cite{Mendes:2025oib,Denicol:2026qqk,Keeble:2026zms}, however, the shear viscosities required for such a breakdown of hydrodynamic universality are considerably larger than those currently expected for neutron-star matter \cite{1976ApJ...206..218F,1979ApJ...230..847F,Shternin:2008es,Alford:2017rxf}.

The scattering of gravitational waves discussed in Sec.~\ref{sec:gw_scatt} provides a complementary illustration of the breakdown of hydrodynamic universality. Unlike the frequencies of the viscous modes, which are determined by the intrinsic dissipative dynamics of the star, the frequency of the incident gravitational wave is externally imposed. Thus, the separation of timescales required for hydrodynamic universality can be compromised simply by increasing the frequency of the incident wave, without modifying the transport properties of the fluid.

In particular, the effects of shear relaxation in Israel-Stewart theory become relevant when the frequency of the gravitational wave, measured in the local rest frame of the fluid, becomes comparable to the inverse shear relaxation time. With the transport prescriptions adopted in this work, neglecting such effects requires
\begin{equation}
    \omega c_\pi t_\eta \ll 1.
\end{equation}
Since causality imposes a lower bound on $c_\pi$, this condition cannot be satisfied at arbitrarily large frequencies. In contrast to the viscous mode spectrum, the separation of timescales required for hydrodynamic universality can therefore become incompatible with causality even at fixed shear viscosity, as the frequency of the perturbation increases.

Interestingly, although minimal Israel-Stewart and BDNK theories predict very similar viscous mode spectra for the transport coefficients considered here, they yield qualitatively different predictions for the absorption of high-frequency gravitational waves. This reflects the distinct ways in which the two theories incorporate transient dissipative dynamics, as discussed in Sec.~\ref{sec:gw_scatt}. We emphasize that the agreement between Navier-Stokes and BDNK theories at high frequencies does not imply that the hydrodynamic gradient expansion remains controlled in this regime.

Taken together, these results demonstrate that the realization of hydrodynamic universality depends not only on the transport properties of the fluid but also on the characteristic scales of the physical process under consideration \cite{Denicol:2026qqk}. While causality imposes a lower bound on the additional timescales introduced in Israel-Stewart and BDNK theories, the requirement that transient contributions remain negligible effectively imposes an upper bound. When these restrictions become incompatible, the breakdown of hydrodynamic universality cannot be avoided. This observation is particularly relevant in the context of BDNK theory, where the freedom in the choice of matching conditions should be exploited not only to ensure causality and stability, but also to preserve, whenever possible, the separation of scales required for a controlled hydrodynamic description.

\section{Conclusions} \label{sec:conclusions}

We have studied axial perturbations of relativistic viscous stars within three formulations of dissipative relativistic hydrodynamics --- Navier-Stokes, minimal Israel-Stewart and BDNK --- and used them to address three distinct physical problems: the free oscillation spectrum, the response to an external gravitomagnetic tidal field, and the scattering of incident gravitational waves. A convenient starting point was the observation, made in Sec.~\ref{sec:framework}, that in the linear axial sector all three theories can be written as particular cases of the Israel-Stewart equations, with the BDNK matching freedom appearing as a particular relation between the heat-flux relaxation time and its coupling to the shear stress [cf.~Eq.~(\ref{eq:BDNKtoIS}) and Table~\ref{tab:theories}]. This common formulation provides a consistent basis for comparing the three frameworks and makes explicit which transport coefficients are probed by each observable.

Our main results are the following.

\emph{(i) The nature of the axial viscous modes.} The family of viscosity-driven modes found in Refs.~\cite{Boyanov:2024jge,Bussieres:2026rnz} is shown to be the stellar counterpart of the transverse shear modes of a homogeneous relativistic fluid. We showed that their frequencies are accurately reproduced both by the flat-space dispersion relation~(\ref{eq:disp-rel-transv-cov}) evaluated with representative background values, and by a Cowling-type approximation in which metric perturbations are discarded. For the transport prescriptions adopted here the Cowling problem is a linear Sturm-Liouville eigenvalue problem in the variable $\Lambda = i\omega(1-i\omega t_{\rm visc})$, which guarantees a discrete, real, ordered spectrum $\{\Lambda_n\}$, $n\in\mathbb{N}$, and yields the mode frequencies in closed form, Eq.~(\ref{eq:cowling_quadratic}). Navier-Stokes theory then supports a single purely diffusive branch, whereas Israel-Stewart and BDNK support a hydrodynamic diffusion branch and a nonhydrodynamic relaxation branch which collide, at $4t_{\rm visc}\Lambda_n=1$, into pairs of propagating damped shear modes with a common damping rate $-1/(2t_{\rm visc})$. 
In the high-viscosity regime, these propagating shear modes bear some resemblance to the torsional oscillations of an elastic crust \cite{Schumaker1983,Samuelsson:2006tt}, although their origin here lies entirely in the transient dissipative dynamics of the fluid.

\emph{(ii) The gravitomagnetic tidal response.} Working to leading order in both the tidal frequency and the shear viscosity --- an order at which the three theories coincide --- we found that the frequency-dependent gravitomagnetic response $\tilde{k}_2^{\rm mag}(\omega)$ interpolates continuously between the static and the irrotational perfect-fluid values of Refs.~\cite{Binnington:2009bb,Landry:2015cva}. The crossover is controlled by a single number, the fundamental eigenvalue $\Lambda_0^{\rm full}$ of the coupled problem, and the response is accurately described by a simple Debye form, Eq.~(\ref{eq:fit}). 

\emph{(iii) Scattering as a nonhydrodynamic probe.} We show that the axial reflectivity $\mathcal{R}^2(\omega)$ distinguishes between the two causal theories (minimal Israel–Stewart and BDNK) much more sharply than the mode spectrum. This sensitivity arises from its dependence on the effective shear viscosity \eqref{eq:eta_star}, which is controlled by the shear relaxation time $\tau_\pi$, vanishing in both BDNK and Navier–Stokes. Thus, in minimal Israel-Stewart theory, the absorption of gravitational waves becomes increasingly suppressed at high frequencies, in contrast to the behavior predicted by Navier-Stokes and BDNK theories.
In this sense the high-frequency reflectivity is a genuinely nonhydrodynamic observable: it is controlled by the transient sector of the theory and not by its leading-order transport coefficients.

\emph{(iv) Causality versus universality.} Taken together, these results show that the realization of hydrodynamic universality depends not only on the transport properties of the fluid but also on the characteristic frequency of the process probing it. Causality places a lower bound on the additional timescales of Israel-Stewart and BDNK theory, while universality places an upper bound; when the two become incompatible the breakdown is unavoidable. This is particularly relevant in BDNK theory, where the additional timescales are associated with the choice of matching conditions and can, in principle, be adjusted. Our results demonstrate that the range of matching prescriptions compatible with both requirements can become progressively narrower and eventually disappear. For the fundamental axial viscous mode, an unavoidable qualitative departure from Navier-Stokes dynamics occurs at $\eta_c\gtrsim1.5\times10^{31}\,\mathrm{g/(cm\,s)}$ for the stellar configuration considered here. In the scattering problem, the separation of timescales required for hydrodynamic universality can instead be compromised by increasing the frequency of the incident gravitational wave at fixed shear viscosity.

It is useful to place these results on an astrophysical scale. For microphysical estimates of neutron star shear viscosity, $\eta \sim 10^{18}$--$10^{20} {\rm g/ (cm \, s)}$~\cite{1976ApJ...206..218F,1979ApJ...230..847F,Shternin:2007ee}, our reference configuration (with $M/R = 0.2$) gives $\Lambda_0/(2\pi) \sim 10^{-10}$--$10^{-8}$ Hz. The corresponding viscous timescale is of the order of years, making the gravitomagnetic response essentially irrotational throughout the gravitational-wave detector band. Likewise, wave absorption is negligible, $1-\mathcal{R}^2\sim10^{-11}$ for frequencies relevant to gravitational-wave experiments. Larger shear viscosities, comparable to those explored here, may instead be sourced effectively by, e.g., turbulent transport in merger remnants \cite{Kochanek1992,Radice:2024gic}.

Our results also motivate further investigations into the construction and application of causal theories of relativistic dissipative hydrodynamics. In particular, ensuring the causality and stability of the equations does not, by itself, guarantee that their predictions are insensitive to the particular formulation employed. Understanding the extent to which the freedom inherent in these formulations can be exploited to preserve hydrodynamic universality, and identifying the physical regimes in which this is no longer possible, remain important open questions. In the context of relativistic stars, addressing these questions beyond linear perturbations, particularly in the nonlinear dynamics of neutron-star mergers, constitutes a natural direction for future investigations.

\section*{Acknowledgments}

A.G.~acknowledges financial support from CAPES (Coordenação de Aperfeiçoamento de Pessoal de Nível Superior). G.S.D.~acknowledges CNPq (Conselho Nacional de Desenvolvimento Científico e Tecnológico), Grant No.~E-26/202.747/2018. G.S.D. and G.S.R.~are supported by CNPq through the INCT-FNA grant 408419/2024-5. R.M.~acknowledges financial support from CNPq as well as FAPERJ, Grant E-26/204.589/2024.

\appendix

\section{Residue comparison: full problem versus Cowling-type approximation} \label{ap:residue}

Computing viscous axial quasinormal modes in the full problem, where fluid and spacetime perturbations are coupled, proves to be numerically challenging. The main difficulty stems from the sharp, narrow features exhibited by the corresponding residue function, which make the identification of its zeros particularly delicate. This behavior is in contrast with the Cowling-type approximation, for which the residue is considerably smoother and better behaved numerically.

\begin{figure}
    \centering
    \includegraphics[width=\linewidth]{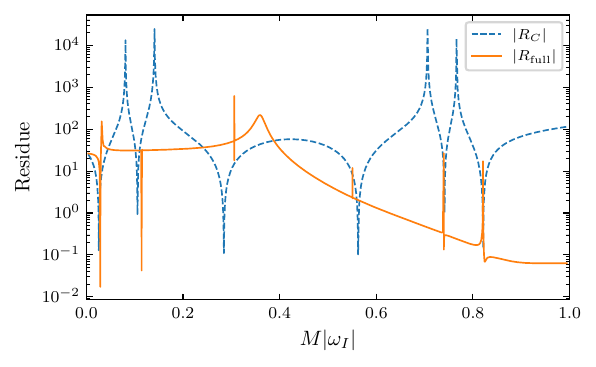}
    \caption{Residues in the Cowling-type approximation ($R_C$) and in the full, coupled problem ($R_{\rm full}$), evaluated along the negative imaginary frequency axis, $\omega = -i|\omega_I|$. We consider $\ell = 2$ in BDNK theory, and a configuration with $M/R = 0.2$, $\eta_c = 3 \times 10^{30} \textrm{g/(cm s)}$, and $c_Q = 1$. The residue in the full problem exhibits significantly narrower features than its Cowling counterpart.}
    \label{fig:residue}
\end{figure}

We illustrate this difference in Fig.~\ref{fig:residue}, where we compare the Cowling and full-problem residues. In the Cowling-type approximation, the residue is defined as
\begin{equation}
R_C(\omega) = \left. \frac{d \log (U_{\rm in})}{dr} \right|_{r_{\rm m}} - \left. \frac{d \log (U_{\rm out})}{dr} \right|_{r_{\rm m}},
\end{equation}
where $U_{\rm out}$ and $U_{\rm in}$ denote solutions integrated, respectively, outward from the stellar center and inward from the stellar surface. The matching condition $R_C(\omega)=0$ ensures continuity of the logarithmic derivative at the matching radius $r_{\rm m} \in (0, R)$.
For the full problem, the corresponding residue is
\begin{equation}
R_{\rm full}(\omega) = \left. \frac{d \log (\psi_{\rm int})}{dr} \right|_{R} - \left. \frac{d \log (\psi_{\rm ext})}{dr} \right|_{R},
\end{equation}
where $\psi_{\rm int}$ and $\psi_{\rm ext}$ are the solutions of the interior and exterior problems, respectively, which are matched at the stellar radius.

Figure~\ref{fig:residue} shows the two residues evaluated along the negative imaginary-frequency axis, $\omega=-i|\omega_I|$, for the BDNK theory and representative values of stellar parameters and transport coefficients. The sharp features are already apparent in this one-dimensional slice of the complex-frequency plane. Identifying the corresponding zeros in the full complex plane can be even more challenging, particularly for higher overtones. In order to deal with this issue, when necessary, we have introduced an artificial parameter $\delta$ multiplying the terms that couple the fluid and spacetime perturbations, and continuously tracked the eigenvalues from $\delta = 0$, corresponding to the Cowling-type approximation, to $\delta=1$, corresponding to the fully coupled problem.

\section{Debye-type response} \label{ap:Debye}

In this Appendix we discuss the motivation for the fitting expression \eqref{eq:fit}. Introducing $P$, $Q$, and $S$ as defined in Eq.~\eqref{eq:SL_coeffs}, and defining $y\equiv Z/r^2$, $f = h_0/r^2$, Eq.~\eqref{eq:tidal-Z} can be recast as
\begin{equation} \label{eq:forced_Cowling}
    (P y')'+ Qy + \Lambda S(y+f)=0,
\end{equation}
where $\Lambda \equiv i\omega$. For the sake of the argument, we disregard the dynamics of $f$, governed by Eq.~\eqref{eq:tidal-h0} and coupled to $Z$, and treat it as a prescribed forcing term. We return to this approximation below.

Now let $y_n$ denote the eigenfunctions of the corresponding homogeneous problem ($f=0$), which reduces to the Cowling equation \eqref{eq:SL}:
\begin{equation}
    (P y_n')'+ Qy_n + \Lambda_n S y_n =0.
\end{equation}
Expanding $y$ and $f$ in this eigenfunction basis, $y = \sum_n c_n y_n$ and $f = \sum_n f_n y_n$, and substituting into Eq.~\eqref{eq:forced_Cowling}, we obtain an algebraic equation for each mode:
\begin{equation}
(\Lambda_n - \Lambda)\, c_n = \Lambda\, f_n.
\label{eq:modal}
\end{equation}
In the time domain this would correspond to
\begin{equation}
\dot{c}_n + \Lambda_n c_n = -\dot{f}_n ,
\label{eq:relaxode}
\end{equation}
which describes each fluid mode relaxing at a rate $\Lambda_n$, while being driven by the time variation of the tidal field. Equation~\eqref{eq:relaxode} thus describes a Debye-type, or relaxational, response. 
In the slow-forcing limit, the driving term becomes negligible, and $c_n\to 0$, corresponding to $Z\to 0$, i.e., the static configuration. Conversely, in the fast-forcing limit, the relaxation term becomes negligible, so that $c_n+f_n$ is approximately conserved. This corresponds to the irrotational limit, $U=0$.

Since the frequency-dependent correction to the static Love number is linear in the perturbation fields, it is expected to inherit their analytic structure, suggesting a representation of the form
\begin{equation}
\tilde{k}_2^{\rm mag}(\omega) = \tilde{k}_2^{\rm mag,sta}
 + \sum_n A_n \frac{\Lambda}{\Lambda_n - \Lambda} .
\label{eq:mittagleffler}
\end{equation}
Taking the fast-forcing limit, $\Lambda \to \infty$, one gets
\begin{equation}
\sum_n A_n = \tilde{k}_2^{\rm mag,sta} - \tilde{k}_2^{\rm mag,irr}.
\label{eq:sumrule}
\end{equation}

Expression \eqref{eq:fit} is then seen as the one-pole truncation of
Eq.~\eqref{eq:mittagleffler},
\begin{equation}
\tilde{k}_2^{\rm mag,fit}(\omega) =
\frac{\Lambda_0\tilde{k}_2^{\rm mag,sta} - \Lambda
      \tilde{k}_2^{\rm mag,irr}}{\Lambda_0 - \Lambda} .
\label{eq:kmagfit}
\end{equation}
The dominance of the fundamental mode in the tidal response is related to the relative sizes of the projection coefficients $f_n$. In particular, the overlap of the tidal forcing $f$ with the nodeless fundamental eigenfunction $y_0$, quantified by $b_0$, is much larger than its overlap with the higher overtones.

Finally, let us note that, in this argument, $\Lambda_0$ corresponds to the fundamental eigenvalue of the Cowling-type approximation. However, the agreement with the numerical results improves substantially when the same expression is used with the fundamental eigenvalue of the coupled problem, which differs from its Cowling counterpart by approximately 10\%. 
This can be understood from the fact that, in the derivation above, $f$ was treated as a prescribed forcing function, whereas in the full problem its dynamics is coupled to that of $y$. It is therefore natural to expect the poles of the full tidal response to be associated with the eigenfrequencies of the coupled system, rather than those of the Cowling-type problem.

An alternative, kinematic interpretation of Eq.~\eqref{eq:kmagfit} follows from the magnetic part of the Weyl tensor, $H_{\mu\nu} \equiv \tfrac{1}{2}\epsilon_{\mu}{}^{\rho\sigma}C_{\rho\sigma\nu\beta}u^{\beta}$, with $\epsilon_{\alpha\beta\gamma} \equiv u^\mu \epsilon_{\alpha \mu \beta \gamma}$ and $\epsilon_{\alpha \mu \beta \gamma}$ the Levi-Civita tensor \cite{Damour:2009vw}. $H_{\mu\nu}$ vanishes in the background and is of first order in axial perturbations. The Ricci identity relates it to the fluid kinematics \cite{Maartens:1997fg},
\begin{equation}
    H_{\mu\nu} = H_{\mu\nu}^{(\sigma)} + H_{\mu\nu}^{(\varpi)},
\end{equation}
with 
\begin{subequations}
\begin{align}
    H_{\mu\nu}^{(\sigma)} &=  \epsilon_{\alpha\beta\langle\mu}     \nabla^\alpha\sigma_{\nu\rangle}{}^\beta, \\
    H_{\mu\nu}^{(\varpi)} &= -\nabla_{\langle\mu}\varpi_{\nu\rangle}
    -2a_{\langle\mu}\varpi_{\nu\rangle},
\end{align}
\end{subequations}
where $\sigma_{\mu\nu}$ is the shear tensor defined in Eq.~\eqref{eq:shear_tensor}, $\varpi_\mu \equiv \tfrac{1}{2} \epsilon_{\mu\alpha\beta}\nabla^\alpha u^\beta$ is the vorticity vector and $a_\mu\equiv u^\alpha\nabla_\alpha u_\mu$ is the fluid four-acceleration.

For the axial perturbations of Sec.~\ref{sec:pertvars}, let $n^\mu = e^{-\lambda/2}\delta^\mu_r$ and define the radial amplitudes by $n^\mu n^\nu \delta H^{(i)}_{\mu\nu} = H^{(i)}_S(r)\,Y_{\ell m}e^{-i\omega t}$, with $i \in \{\sigma,\varpi\}$. A direct computation gives
\begin{subequations}
\begin{align}
    H_S^{(\sigma)} = & C(r)\left[ \left(\frac{Z}{r^2}\right)' 
    -i\omega\frac{h_1}{r^2} \right], \\
    H_S^{(\varpi)} =& -C(r)\left(\frac{Z+h_0}{r^2}\right)',
\end{align}
\end{subequations}
with $C(r)\equiv\ell(\ell+1)e^{-(\lambda+\nu)/2}/2$.
%Although the individual contributions depend explicitly on the fluid velocity through $Z\equiv e^\nu U-h_0$, this dependence cancels in their sum. Hence, the total radial magnetic Weyl amplitude depends explicitly only on the metric perturbations, whereas its kinematic decomposition retains information about the underlying fluid motion.

To connect the above decomposition with Eq.~\eqref{eq:kmagfit}, we introduce the relative complex amplitudes
\begin{equation}
    \chi_\sigma\equiv\frac{H_S^{(\sigma)}}{H_S},
    \qquad
    \chi_\varpi\equiv\frac{H_S^{(\varpi)}}{H_S}.
\end{equation}
Under the approximations adopted above---the forced Cowling equation~\eqref{eq:forced_Cowling}, the neglect of $h_1$, and a single eigenfunction in both expansions---they become independent of the radial coordinate. For the fundamental mode,
\begin{equation}
    \chi_\sigma=-\frac{\Lambda}{\Lambda_0-\Lambda},
    \qquad
    \chi_\varpi=\frac{\Lambda_0}{\Lambda_0-\Lambda}.
\end{equation}
and Eq.~\eqref{eq:kmagfit} can be rewritten as
\begin{equation}
    \tilde{k}_2^{\mathrm{mag,fit}}(\omega)
    =
    \tilde{k}_2^{\mathrm{mag,irr}}\chi_\sigma
    +
    \tilde{k}_2^{\mathrm{mag,sta}}\chi_\varpi.
\end{equation}
The gravitomagnetic response is thus a superposition of the irrotational and
static responses, weighted by the relative shear and vorticity contributions to
the radial magnetic Weyl curvature.
This allows us to interpret the origin of the two limits as follows. The radial magnetic tidal curvature has two kinematic sources, each suppressed by a different mechanism. In a perfect fluid, conservation of circulation preserves the vanishing vorticity, so the curvature must be supported entirely by shear, $(\chi_\sigma,\chi_\varpi)=(1,0)$, corresponding to the irrotational response. Conversely, when viscous diffusion acts on a timescale shorter than the tidal-field variation, differential rotation---and hence shear---is erased, while viscous torques, which violate circulation conservation, generate vorticity. The curvature is then supported entirely by vorticity, $(\chi_\sigma,\chi_\varpi)=(0,1)$, yielding the static response. Viscosity thus mediates the transition between these two kinematic sources, with $\{\chi_\sigma,\chi_\varpi\}$ quantifying the extent to which this transition has occurred at a given forcing frequency.

\section{WKB-type analysis for gravitational-wave scattering} \label{ap:wkb}

For $\omega R \gg 1$, we may neglect the potential $V$ and the fluid source in Eq.~\eqref{eq:RW_sourced_2}, and consider a WKB ansatz of the form
\begin{equation}
\psi(r_*) = \frac{1}{\sqrt{k(r_*)}} \left[ C_+e^{i\int^{r_*}k(x)\,dx} + C_-e^{-i\int^{r_*}k(x)\,dx} \right],
\end{equation}
where the two terms represent outgoing and ingoing waves, respectively. Regularity at the stellar center requires $\psi(0) = 0$, which fixes $C_- = - C_+$. Thus, the ingoing and outgoing waves have equal amplitudes at the center. At the surface, with $R_* = r_*(R)$,
\begin{equation}
|\psi_{\rm in}(R_*)| \propto e^{\int_0^{R_*} k_I dr_*},
\qquad
|\psi_{\rm out}(R_*)| \propto
e^{-\!\int_0^{R_*} k_I dr_*},
\end{equation}
so the ingoing wave is attenuated as it propagates toward the center, while the outgoing wave is attenuated as it propagates back toward the surface. Since the exterior is nonabsorbing, the ratio of the two amplitudes at the stellar surface determines the ratio of the corresponding asymptotic amplitudes:
\begin{equation}\label{eq:R2_step}
\mathcal{R}^2 \simeq 
\left|\frac{\psi_{\rm out}(R_*)}{\psi_{\rm in}(R_*)}\right|^2
= e^{-4\!\int_0^{R_*}\!\! k_I\,dr_*}.
\end{equation}

Assuming $16 \pi |\eta_\star| e^{\nu/2}\ll \omega$, Eq.~\eqref{eq:localdisp} yields $k = k_R +i k_I  \simeq \omega + 8\pi i \eta_\star e^{\nu/2}$, that is,
\begin{equation}
    k_R \simeq \omega -8\pi e^{\nu/2}\textrm{Im}(\eta_\star), \quad
    k_I \simeq 8\pi e^{\nu/2}\textrm{Re}(\eta_\star),
\end{equation}
and Eq.~\eqref{eq:R2_step} becomes
\begin{equation}\label{eq:R2_wkb}
    \mathcal{R}^2 \simeq \exp\left[ - 32\pi\int_0^{R_*} \textrm{Re}(\eta_\star) e^{\nu/2} dr_* \right].
\end{equation}
For our choice of transport coefficients, the effective viscosity $\eta_\star$ in minimal Israel–Stewart theory differs from its Navier–Stokes/BDNK counterpart by by an $r$-independent factor, such that $\textrm{Re}(\eta_\star^\textrm{IS}) = \mathrm{Re} (\eta_\star^\textrm{NS/BDNK})/(1+\omega^2 c_\pi^2 t_\eta^2)$. It then follows from Eq.~\eqref{eq:R2_wkb} that
\begin{equation}
    \mathcal{R}^2_\textrm{IS}(\omega) \simeq \left[\mathcal{R}^2_\textrm{NS/BDNK}(\omega)\right]^{1/(1+\omega^2 c_\pi^2 t_\eta^2)},
\end{equation}
which is precisely Eq.~\eqref{eq:R2_relation} in the main text.

\bibliography{refs}
\bibliographystyle{apsrev4-2}

\end{document}